\documentclass[runningheads]{llncs}
\pdfoutput=1 
\usepackage[T1]{fontenc}
\usepackage{esvect}
\usepackage{amsmath}
\usepackage{amssymb}
\usepackage{graphicx}
\usepackage[hidelinks]{hyperref} 
\usepackage{ifthen}
\usepackage{xcolor}
\usepackage[normalem]{ulem}
\usepackage{booktabs}
\usepackage{array}
\usepackage{multirow}
\usepackage{tabularx}
\usepackage{makecell}
\usepackage{pifont}
\usepackage{microtype}
\usepackage{url}
\usepackage[section]{placeins}
\usepackage{tikz}
\usepackage{pgfplots}
\usepgfplotslibrary{groupplots}
\usepackage{comment}
\usetikzlibrary{arrows.meta,positioning,fit,calc,shapes.geometric,backgrounds}
\pgfplotsset{compat=1.17}
\pgfplotsset{
  every axis/.append style={font=\small},
  every axis legend/.append style={font=\scriptsize},
  tick label style={font=\scriptsize},
  label style={font=\small}
}
\definecolor{phaseone}{RGB}{246,239,214}
\definecolor{phasetwo}{RGB}{233,225,243}
\definecolor{knowledge}{RGB}{219,231,245}
\definecolor{repository}{RGB}{223,238,221}
\definecolor{nodefill}{RGB}{246,246,246}
\definecolor{accent}{RGB}{68,114,196}

\tikzset{
  stage/.style={draw, rounded corners=3pt, fill=nodefill, minimum height=8mm, minimum width=25mm, align=center, font=\small},
  bigstage/.style={draw, rounded corners=4pt, fill=nodefill, minimum height=11mm, minimum width=34mm, align=center, font=\small\bfseries},
  phasebox/.style={draw, rounded corners=7pt, inner sep=6pt},
  flow/.style={-{Stealth[length=2.2mm]}, thick},
  dashedflow/.style={-{Stealth[length=2.2mm]}, thick, dashed},
  data/.style={draw, cylinder, shape border rotate=90, aspect=0.27, minimum height=12mm, minimum width=24mm, align=center, font=\small\bfseries, fill=white},
  extinput/.style={draw, rounded corners=4pt, minimum height=10mm, minimum width=28mm, align=center, font=\small, fill=white}
}

\begin{document}

\title{Semantic and Provenance-Aware Selection of Incident Response Playbooks through Attack-Graph-Based Repository Enrichment\texorpdfstring{\thanks{This is the extended version of the paper of the same title that has been accepted for publication at the Workshop on Security and Artificial Intelligence (SECAI~2026), held in conjunction with ESORICS~2026. The workshop paper will appear in the Springer proceedings of the ESORICS~2026 International Workshops. This extended version adds formal definitions, implementation details, and further analyses.}}{}}
\titlerunning{Semantic and Provenance-Aware Playbook Selection}

\author{Mehdi Akbari Gurabi\inst{1,2}\orcidID{0000-0002-1734-8367} \and
Ömer Sen\inst{1} \orcidID{0000-0002-7061-5057} \and
Pedram Ahmadiyeh\inst{2} \orcidID{0009-0004-4168-3394} \and Hatice Taylan Agir\inst{2} \orcidID{0009-0006-3486-3420} \and Roman Matzutt\inst{1,2}\orcidID{0000-0002-4263-5317} \and Andreas Ulbig\inst{1,2} \orcidID{0000-0001-5834-1842} \and Stefan Decker\inst{1,2}\orcidID{0000-0001-6324-7164}}
\authorrunning{M. Akbari Gurabi et al.}
\institute{Fraunhofer FIT, Sankt Augustin, Germany \\
\and
RWTH Aachen University, Aachen, Germany}

\maketitle

\begin{abstract}
Security Orchestration, Automation, and Response (SOAR) platforms increasingly rely on machine-readable incident response playbooks. However, playbook generation and incident-time selection are commonly treated as separate tasks, leaving their relationship with attack modelling, defensive knowledge, and repository management insufficiently specified. We present a dual-phase framework that connects these tasks. First, attack-graph-derived incidents are transformed into provenance-rich records and exported as normalised machine-readable playbooks. The generated playbooks are then integrated with heterogeneous community playbooks in an ontology-backed repository linking MITRE ATT\&CK techniques, CVE evidence, digital artefacts, and MITRE D3FEND defensive knowledge. Second, incident-time candidate retrieval combines direct attack provenance, precomputed Sentence-BERT links, and ontology-mediated associations. Candidates are ranked using transparent multi-criteria decision-making and coverage-aware objectives. We evaluate the framework at the technical and construct levels using a bounded benchmark of industrial control system profiles and a heterogeneous community playbook corpus. The evaluation covers deterministic generation, repository reduction, semantic integration, candidate retrieval, and reproducible ranking. Repository enrichment significantly increases the ATT\&CK coverage reachable through the candidate pool. Coverage-primary ranking improves the use of this additional coverage, while compact multi-playbook portfolios recover nearly all reachable coverage. The framework therefore provides a reproducible basis for provenance-aware playbook decision support. Operational correctness, actionability, and expert validation remain outside the scope of this evaluation.

\end{abstract}

\section{Introduction}\label{sec:intro}
Security Operations Centres (SOCs) increasingly rely on structured and tool-supported incident handling to cope with workloads that exceed purely manual workflows \cite{req}. Security Orchestration, Automation, and Response (SOAR) platforms support this transition by coordinating response actions and reducing repetitive analyst effort \cite{AI4SOAR2024}. Incident response playbooks capture procedural knowledge for detection, containment, eradication, and recovery, as reflected in established guidance on incident handling
\cite{NIST800-61r2}. To support automation, auditing, and exchange across tools and organisations, such playbooks must be represented in structured, machine-readable, and interoperable forms. The Collaborative Automated Course of Action Operations (CACAO) specification provides a relevant open standard for this purpose \cite{OASIS-CACAO}. Complementary knowledge bases such as MITRE ATT\&CK and D3FEND provide vocabularies for adversarial techniques, for defensive techniques, and for reasoning about digital artefacts \cite{Strom2018ATTACK}. D3FEND is particularly relevant because it relates defensive techniques to security artefacts that can bridge attack context and response actions \cite{MITRED3FEND}. However, these building blocks do not by themselves solve the problem of selecting suitable playbooks from a growing repository.

Even if playbooks are available in standardised or partly standardised forms, teams still need a principled way to connect response steps with their operational context~\cite{SHAKED2023}. The steps must also be connected with the attack context, digital artefacts, defensive techniques, and provenance. Generation approaches can derive response actions from attack models or threat intelligence, but they often stop at producing workflow artefacts~\cite{Empl2024}. Selection approaches, in contrast, usually assume an existing repository~\cite{Kraeva2021MetricLearning}, without testing whether generated playbooks improve downstream selection.

This paper addresses the gap through a dual-phase framework that generates and selects playbooks with the help of semantic links and provenance. The generation phase transforms attack models into normalised machine-readable records, minimal CACAO-shaped JSON, and repository entries for the ontology. The selection phase retrieves and ranks community and generated playbooks for a concrete incident context. Sentence-BERT (SBERT) provides candidate semantic links between playbook steps written in natural language and defensive techniques. Retrieval and ranking remain inspectable, because they rely on ontology relations, direct ATT\&CK provenance, multi-criteria decision-making (MCDM) scoring, and portfolio selection. Throughout the paper, \emph{closed-loop} denotes closure at the repository level: generated records are inserted into the repository that is used for subsequent selection. It does not denote autonomous execution or learning from live response outcomes.

A related challenge is the lack of large and structured corpora of paired playbooks for data-driven security automation. For example, translating legacy or semi-structured playbooks into CACAO requires representative playbooks and, ideally, paired source--target examples \cite{cyberguard}. Although this work does not train a learning-based model, systematic playbook generation under
controlled configurations can provide a basis for future dataset construction, benchmarking, and learning-based playbook transformation.\\

\noindent \textbf{Research Questions:} The paper is guided by three research questions.

\begin{itemize}
    \item \textbf{RQ1.} How can playbooks and their provenance be represented in a machine-interpretable repository?
    \item \textbf{RQ2.} How can structured attack knowledge be used to generate incident response playbooks for repository enrichment?
    \item \textbf{RQ3.} How can incident response playbooks be selected from a repository in a transparent and context-aware manner?
\end{itemize}

\noindent\textbf{Contributions:}
This paper makes four contributions. First, it formalises the entities and relations required to represent playbooks together with attack techniques, digital artefacts, defensive knowledge, Common Vulnerabilities and Exposures (CVE) entries, hosts, provenance, and workflow steps. Second, it provides a deterministic pipeline for populating the repository. The pipeline combines incident derivation from attack graphs, countermeasure ranking derived from the Common Vulnerability Scoring System (CVSS), normalised serialisation, and insertion into the ontology. Third, it develops an approach to playbook selection that combines candidate links from SBERT, explicit ATT\&CK provenance, criteria derived from the ontology, transparent MCDM ranking, and portfolio selection oriented towards coverage. Fourth, it evaluates repository augmentation under source-conditioned and source-restricted selection. The evaluation uses direct, inferred, combined, achievable, and normalised ATT\&CK recall as well as ATT\&CK recall at the portfolio level. The evaluation therefore addresses representation, integration, retrieval, and selection rather than autonomous incident response.\\

\noindent\textbf{Structure:} The remainder of the paper is structured as follows. Section~\ref{sec:related} positions the work against prior research on attack
modelling, playbook representation and standards, threat--defence ontologies, and playbook selection. Section~\ref{sec:model} defines the shared system model used by both phases. Section~\ref{sec:architecture} turns this model into two connected workflows, one for populating the repository and one for selecting playbooks at incident time. Section~\ref{sec:evaluation} evaluates generation, repository
integration, retrieval, reduction, and selection, while Section~\ref{sec:discussion} discusses the implications, limitations, and
directions for future work. Section~\ref{sec:conclusion} concludes the paper.

\section{Background and Related Work}\label{sec:related}
This section reviews the foundations for automated incident response playbooks: attack modelling, playbook representation and standards, threat--defence ontologies, and playbook selection.

\subsection{Attack Modelling and Incident Derivation}
Automated playbook generation requires an explicit representation of adversarial progression. Attack trees and attack graphs formalise how attackers move through a system~\cite{Sheyner2002AttackGraphs,Swiler2001AttackGraphTool}, while logic-based frameworks such as MulVAL infer feasible multi-stage attack paths from topology, privilege, and vulnerability information~\cite{Ou2005MulVAL}. These models are useful when preparing incident response, because incidents can be derived systematically instead of relying only on isolated alerts or manually written scenarios.

Automatic incident response (AIR) complements attack modelling by focusing on how incidents are detected and handled. Rule-based AIR systems are valued for transparency and operational controllability~\cite{incidentresponse,AutomaticIR}, whereas systems based on machine learning or large language models (LLMs) promise flexibility in more complex scenarios~\cite{AI4SOAR2024,Paduraru2025}. However, data-driven approaches often depend on labelled historical data and may be difficult to interpret operationally. Actionable threat intelligence further shows the value of connecting observed incidents to adversarial techniques~\cite{AutomaticIR}. However, such approaches inform the responder about related threats and do not provide complete response playbooks that follow the response lifecycle. Approaches to playbook generation, in turn, derive machine-readable playbooks from structured incident data~\cite{Paduraru2025} or security advisories~\cite{Empl2024}, but not from the provenance of attack paths.

Response support that is derived from attacks is especially relevant for critical infrastructures and industrial control systems (ICS), where response requires process discipline, coordination, and recovery support. AIR4ICS focuses on agile incident response in ICS environments~\cite{Smith2021AIR4ICS}, and Staves et al. propose a broader framework for response and recovery for ICS operators~\cite{Staves2022}. Mouratidis et al. introduce a modelling language for cyber security incident handling in critical infrastructures~\cite{Mouratidis2023}. These works address important operational realities of ICS response, but they do not connect playbook generation with playbook selection at incident time. In this study, the connection to ICS is the selection benchmark, whose profiles are labelled by sector. The same profiles provide the vulnerability and technique inputs for repository construction on synthetic network topologies.

\subsection{Playbook Representation and Standards}
Incident response playbooks appear in heterogeneous formats. These range from informal documents and process descriptions in the style of the Business Process Model and Notation (BPMN) up to proprietary orchestration workflows. This heterogeneity limits portability, reuse, and interoperability across tools and organisations~\cite{akbari2022sasp,Schlette2024}. The problem is particularly visible in SOAR environments, where playbooks may act as fully or partly executable workflows but remain tied to the representations and execution models of a vendor~\cite{SAPPAN}. Standardisation efforts such as IACD~\cite{IACD}, COPS\footnote{COPS: Collaborative Open Playbook Standard (DEMISTO), \url{https://github.com/demisto/COPS}, Accessed: 2026-06-07}, and OASIS CACAO~\cite{OASIS-CACAO} address this issue by defining machine-readable representations for cyber response workflows that do not depend on a vendor.

Recent research has extended playbook engineering based on standards, including the generation of ICS vulnerability playbooks~\cite{Empl2024} and knowledge management systems for CACAO playbooks~\cite{TSIRAKIS2025}. Shaked et al. further propose a formal, model-based methodology for designing incident response playbooks, which addresses the need for a more disciplined representation and coordination of response procedures~\cite{Shaked2022playbook}. CACAO is particularly relevant to our work because it provides workflow semantics, metadata, and support for manual and automated actions~\cite{OASIS-CACAO}. Nevertheless, existing approaches often address representation, generation, or management separately and do not link a lifecycle structure that humans can read, a machine-readable workflow representation, and selection from a repository. Evidence from practitioners also shows that formal expressiveness alone is insufficient. Playbook frameworks must remain understandable, adaptable, and usable in realistic response settings~\cite{Stevens2022Ready}. In this work, CACAO serves as the export target of the generation pipeline for the purpose of interoperability.

\subsection{Ontologies for Threat--Defence Knowledge}
A shared semantic layer is required to connect modelled attack behaviour to defensive capabilities. MITRE ATT\&CK provides a vocabulary for the attacker's side, namely adversarial tactics and techniques. It is a curated knowledge base of adversary behaviour that is based on real-world observations. Tactics express the objective of an adversary, and techniques describe how this objective is achieved~\cite{Strom2018ATTACK}. D3FEND provides a vocabulary for the defender's side, namely defensive techniques and their relationships to artefacts that are relevant to security. It is a knowledge graph of cybersecurity countermeasures in which offensive and defensive techniques are both related to digital artefacts~\cite{MITRED3FEND}. Digital artefacts therefore form the bridge between the two sides: attacks modify or expose artefacts, and defensive actions operate on related artefacts to detect, isolate, evict, or restore affected system elements. The links between offensive and defensive techniques are inferred through these artefacts, because D3FEND does not list exhaustive mitigation links between individual techniques.

Structured and semantic representations are also used for response knowledge. Haque and Krishnan exchange threat intelligence in the Structured Threat Information Expression (STIX) format and use it to trigger predefined courses of action~\cite{incidentresponse}. Leite et al. map network incidents to the ATT\&CK techniques described in intelligence reports~\cite{AutomaticIR}. For playbooks, the SASP approach uses semantic web technologies to capture response and recovery steps in a standardised and common vocabulary, which supports the sharing of playbooks across organisations~\cite{akbari2022sasp}. Requirements derived from expert interviews on playbook-assisted incident response likewise include machine-readability, shareability, and the integration of external information such as tactics, techniques, and procedures~\cite{req}. At the modelling level, the language of Mouratidis et al. represents the lifecycle of incident handling from three views, namely critical information infrastructures, threat and risk analysis, and incident response~\cite{Mouratidis2023}.

In this work, a defensive technique is treated as a candidate countermeasure for an attack technique when both are linked to the same digital artefact. During generation, these links provide the countermeasures for the techniques of an attack path. During selection, they connect the defensive techniques of a playbook to the attack techniques of the incident.

\subsection{Playbook Selection and Automation}
Selecting the most fitting playbook from a repository is a key functionality of playbook-assisted incident response~\cite{req}, but it is still insufficiently formalised. Real-world playbooks are heterogeneous in scope and structure, so they often cannot be reused without adaptation. Selection is therefore a question of fit to the context and not a simple lookup task~\cite{Schlette2024}. In practice, response knowledge often resides with experienced analysts and in unstructured or semi-structured playbooks, which limits the automation and scalability of response processes~\cite{req}. Existing selectors can be roughly grouped into heuristic or rule-based approaches, recommenders based on machine learning, and semantic retrieval approaches. Heuristic approaches are simple to operate but brittle. Machine-learning approaches require training data and may be opaque. Semantic approaches improve traceability by linking incident characteristics to formal knowledge structures~\cite{AutomaticIR}. Semantic matching with SBERT is useful for aligning heterogeneous textual steps with formal concepts~\cite{Reimers2019SentenceBERT}. However, semantic retrieval alone does not solve the ranking problem when several candidate playbooks are relevant.

Playbook recommendation has also been formulated as a metric-learning problem~\cite{Kraeva2021MetricLearning}. This illustrates that learned similarity can support ranking beyond static mappings from alerts to playbooks. Such approaches nevertheless operate on an available candidate collection and do not address how this collection is populated.

Operational context is also important when designing or selecting response procedures. Shaked et al. argue for operations-informed playbooks that account for organisational capability and impact considerations~\cite{SHAKED2023}. Recent systems such as AI4SOAR show the potential of automation and orchestration during response~\cite{AI4SOAR2024}. The generation of CACAO playbooks from structured incident data with LLMs illustrates how procedural content can be produced automatically~\cite{Paduraru2025}. These developments increase the need for repository governance and explainable ranking. When generated playbooks and playbooks from vendors coexist, analysts need to understand why a playbook is recommended and how it relates to the incident context.

Taken together, prior work provides important but largely separate capabilities: attack modelling supports incident derivation, playbook standards support machine-readable representation, threat--defence knowledge bases support semantic association, and recommendation or automation methods support decisions at incident time. The remaining gap is the integration of these capabilities into one repository workflow that preserves provenance. Such a workflow populates the repository from attack models and selects playbooks at incident time in a transparent way that is supported by an ontology. This paper addresses the gap by connecting three parts in one evaluated workflow: generation from attack graphs, repository insertion with provenance, and playbook ranking that takes coverage into account. SBERT links the steps of community playbooks, which are written in natural language, to defensive techniques. Candidates are then ranked through explicit ontology relations, direct attack provenance, and declared coverage criteria.

\section{System Model}\label{sec:model}
We model playbook-assisted incident response as a pipeline that augments a repository and supports a decision. The pipeline maps structured attack representations to incident contexts, materialises records with their provenance, retrieves candidates, and ranks them for a concrete incident. The model separates three layers: an attack and scenario layer, a knowledge layer that connects ATT\&CK, artefacts, and D3FEND, and a repository layer that contains community and generated playbooks. Table~\ref{tab:notation} summarises the principal symbols used throughout the
model. The two directions of the model can be summarised conceptually as
\[
\textit{Attack Model}
\rightarrow
\textit{Generated Incident Context}
\rightarrow
\textit{Repository Entry},
\]
for repository population, and
\[
\textit{Scenario Profile} + \textit{Repository}
\rightarrow
\textit{Candidate Set}
\rightarrow
\textit{Ranked Playbook},
\]
for selection at incident time.

\begin{table}[ht]
\centering
\caption{Principal notation used in the system model.}
\label{tab:notation}
\scriptsize
\setlength{\tabcolsep}{3pt}
\renewcommand{\arraystretch}{0.9}
\begin{tabularx}{\textwidth}{
>{\raggedright\arraybackslash}p{0.24\textwidth}X}
\toprule
\textbf{Symbol} & \textbf{Meaning}\\
\midrule

$G=(V_f\mathbin{\dot\cup}V_r,E)$ & Forward-oriented MulVAL derivation graph obtained by reversing the MulVAL XML arcs, with fact nodes $V_f$, rule nodes $V_r$, and edges $E$\\

$\operatorname{Paths}_{\mathrm{exec}}(G)$ & Breadth-first rule-node paths beginning adjacent to an
\texttt{attackerLocated} fact and ending at a sink \texttt{execCode} fact\\

$\begin{aligned}[t]
&g(r),\ \mathcal{F}_{\mathrm{exec}},\\[-2pt]
&\lambda_T:\mathcal{F}_{\mathrm{exec}}\rightarrow\mathcal{T},
\ \tau(\pi)
\end{aligned}$ &
First fact derived by rule node $r$; eligible \texttt{execCode} facts; mapping from eligible facts to ATT\&CK identifiers; and the ordered technique sequence extracted from path $\pi$\\

$ I=(\mathcal{T}_I,\mathcal{C}_I,\mathcal{H}_I,\mathcal{A}_I,\sigma) $ & Incident techniques, CVEs, hosts or assets, digital artefacts, and source scenario or generation case; $\mathcal{T}_I$ is ordered during generation and treated as a set for coverage\\

$\begin{aligned}[t]
&A_T(t),\ D(a),\\[-2pt]
&\mathcal{D}_{\mathrm{link}}(P)
\end{aligned}$ &
Artefacts reachable from technique $t$ through admitted D3FEND relations; D3FEND techniques linked to artefact $a$; and D3FEND techniques explicitly linked to steps of playbook $P$\\

$\mathcal{R}=\mathcal{R}_c\cup\mathcal{R}_g$ &
Repository comprising community and generated subsets whose entries contain playbooks, metadata, and provenance\\

$\begin{aligned}[t]
&\mathrm{Gen}_{K}(I;M,s),\\[-2pt]
&\rho_N(\mathcal{R}_g)
\end{aligned}$ &
Playbook generated from incident context $I$ under mappings $M$, seed $s$, and per-phase cap $K$; and scenario-wise reduction of the generated repository with maximum per-scenario cap $N$\\

$\begin{aligned}[t]
&\mathcal{P}_{\mathcal{R}}(I), \mathrm{rel}_{dir}(P,I),\\[-2pt]
&\mathrm{rel}_{inf}(P,I)
\end{aligned}$ &
Source-scoped candidate set and the direct and inferred relevance predicates used to construct it\\

$\begin{aligned}[t]
&DC,\ DAC,\ DTC,\\[-2pt]
&TC,\ RC,\ CC,\ AC
\end{aligned}$ &
Defence, digital-artefact, and direct ATT\&CK coverage; scenario relevance; pool-normalised model-derived relative risk reduction; CVE coverage; and action-budget fit\\

$S_{\mathrm{cov}},\ S_{\mathrm{CL}},\ P^\star$ &
Coverage-only score, closed-loop-balanced score, and deterministic top-ranked playbook\\

$\begin{aligned}[t]
&\mathcal{T}_{dir}(P),\
 \mathcal{T}_{inf}(P,I),\\[-2pt]
&\mathcal{T}_{cov}(P,I)
\end{aligned}$ &
Direct-provenance, incident-specific inferred, and combined ATT\&CK coverage sets\\

$\begin{aligned}[t]
&Recall(P,I),\\[-1pt]
&Achievable(I,\mathcal{P}),\\[-2pt]
&NRecall(P,I,\mathcal{P})
\end{aligned}$ &
Selected combined recall, candidate-pool coverage ceiling, and selected coverage normalised by that ceiling\\

$P^\star_{\mathrm{CP}},\ P^\star_{\beta},\ B(I)$ &
Coverage-primary top-1 choice, relative-coverage-constrained top-1 choice with retention factor $\beta$, and greedy portfolio of at most $m$ playbooks\\

\bottomrule
\end{tabularx}
\end{table}

\subsection{Attack and Incident Context Model}
Let $G = (V_f \mathbin{\dot{\cup}} V_r, E)$ be the forward-oriented MulVAL derivation graph, where $V_f$ and $V_r$ contain fact and rule nodes, respectively. The implementation reverses MulVAL XML arcs before traversal. Let $\operatorname{Paths}_{\mathrm{exec}}(G)$ contain the paths of rule nodes that are found by breadth-first search, begin next to an \texttt{attackerLocated} fact, and end at a sink \texttt{execCode} fact. Let $\mathcal{T}$ denote the universe of ATT\&CK techniques, and let $g(r)$ denote the first fact derived by rule node $r$. Let $\mathcal{F}_{\mathrm{exec}}\subseteq V_f$ contain the eligible \texttt{execCode} facts, which have complete evidence on the CVE, the CVSS vector, exploitability, and impact. The mapping $\lambda_T:\mathcal{F}_{\mathrm{exec}}\rightarrow\mathcal{T}$ assigns each eligible fact its parsed ATT\&CK identifier. The extraction map is

\begin{equation}\label{eq:attack-sequence}
\tau:\operatorname{Paths}_{\mathrm{exec}}(G)
\rightarrow\mathcal{T}^{*},
\tau(\pi)
=
\left\langle
\lambda_T(g(r_i))
\;\middle|\;
r_i\in\pi,\;
g(r_i)\in\mathcal{F}_{\mathrm{exec}}
\right\rangle .
\end{equation}
Facts not belonging to $\mathcal{F}_{\mathrm{exec}}$ are omitted by the implementation.

\noindent Generated paths and the profiles used at selection time are represented by
\begin{equation}\label{eq:incident-context}
    I=(\mathcal{T}_I,\mathcal{C}_I,\mathcal{H}_I,\mathcal{A}_I,\sigma),
\end{equation}
where $\mathcal{T}_I$ is ordered for generated paths and treated as a set for selection coverage, and $\mathcal{C}_I$ is optional CVE evidence. The set $\mathcal{H}_I$ contains infrastructure hosts or assets, $\mathcal{A}_I$ contains digital artefacts derived from the ontology, and $\sigma$ identifies the source scenario or generation case.

The same structure of the incident context serves a different role in each of the two phases. During repository population, the context is instantiated from an enumerated attack path. It therefore carries provenance from the topology and vulnerability model that were used for generation. During selection, the benchmark profile provides the ordered ATT\&CK context and its source identifier. CVE evidence is optional, and host or artefact evidence need not be present explicitly. For generated incidents, the evidence derived from CVSS for the eligible \texttt{execCode} facts supports the risk calculations used for countermeasure ranking in Phase~1. In the evaluated selector, $\mathcal{A}_I$ is not supplied as an explicit benchmark field. It is instantiated from the distinct artefact URIs returned by the ontology query for the scenario.

\subsection{Knowledge and Ontology Layer}
MITRE ATT\&CK provides the vocabulary of adversarial techniques \cite{Strom2018ATTACK}, and D3FEND provides defensive techniques and their relations to artefacts \cite{MITRED3FEND}. Let $A_T(t)$ contain the artefacts reached from ATT\&CK technique $t$, directly or through an ATT\&CK ancestor, by an admitted D3FEND predicate. Let $D(a)$ contain the D3FEND defensive techniques linked to artefact $a$. The implemented path of candidate evidence is
\begin{equation}\label{eq:semantic-chain}
t\xrightarrow{\,r_a\,}a\xleftarrow{\,r_d\,}d,
\qquad
a\in A_T(t),\quad d\in D(a),
\end{equation}
where $r_a$ and $r_d$ are subproperties (\texttt{rdfs:subPropertyOf}) of the D3FEND relation \texttt{may-be-associated-with}, resolved with RDFS-Plus inference in the repository. Links from an ATT\&CK technique to an artefact may additionally be inherited through an ATT\&CK ancestor. This path supports candidate retrieval; it does not prove that $d$ mitigates $t$.

In this model, \emph{digital artefact} refers to technical objects represented through the ontology layer, such as files, processes, accounts, or objects that can be observed on the network. Infrastructure hosts and assets remain separate evidence in $\mathcal{H}_I$ and are not merged with $\mathcal{A}_I$.

\subsection{Playbook Model}\label{sec:playbook-model}
A generated playbook is represented as a normalised workflow record with provenance and optional phase labels for Detection, Containment, Eradication, and Recovery. These four categories are adapted from the lifecycle of incident handling in NIST SP~800-61 Rev.~2~\cite{NIST800-61r2}.\footnote{Rev.~2 was superseded in April 2025 by NIST SP~800-61 Rev.~3: \url{https://doi.org/10.6028/NIST.SP.800-61r3}} Its Preparation and Post-Incident Activity phases are not modelled. An action is abstracted as $\alpha=(cmd,art,def)$, where $cmd$ is an instruction, $art$ a digital artefact, and $def$ a linked D3FEND technique. The implementation exports JSONL/CSV records and minimal CACAO-shaped JSON. Selection operates on the corresponding OWL/RDF entries.

The $(art,def)$ components make the workflow content semantically traceable to the knowledge layer, and $cmd$ preserves the instruction of the playbook record. Lifecycle labels are treated as structural metadata. Generated records may contain the configured Detection, Containment, Eradication, and Recovery labels. Community records are heterogeneous and may omit phases or encode them differently.

\subsection{Repository Integration}

The repository couples generation and selection:
\begin{equation}\label{eq:repository}
\mathcal{R}=\mathcal{R}_c\cup\mathcal{R}_g,\qquad
\mathcal{R}_x=\{(P_j,\mu_j,\nu_j)\mid \mathrm{source}(P_j)=x\}.
\end{equation}
Here $\mathrm{source}(P)\in\{c,g\}$ denotes community or generated origin, $\mu$ denotes repository metadata, and $\nu$ denotes provenance linking a playbook to available ATT\&CK techniques, CVEs, hosts, artefacts, D3FEND techniques, paths, phases, and model-derived risk values.

The workflow record, its metadata, and its available provenance are stored as distinct but linked components in the shared knowledge layer. The same entry can therefore be retrieved directly through its provenance and indirectly through inference over the ontology.

Generated playbooks are inserted through
\begin{equation}\label{eq:insert}
\begin{aligned}
P^{\mathrm{gen}}
&= \mathrm{Gen}_{K}(I;M,s),\\
\mathrm{Ins}(\mathcal{R},I;K,M,s)
&= \mathcal{R}\cup
\left\{
\left(
P^{\mathrm{gen}},
\mu(P^{\mathrm{gen}}),
\nu(P^{\mathrm{gen}},I)
\right)
\right\}.
\end{aligned}
\end{equation}
Here, $\mathrm{Gen}_{K}(I;M,s)$ denotes the playbook generated from incident context $I$ under fixed mappings $M$, a deterministic seed $s$, and a cap $K$ on the number of countermeasures per phase. The functions $\mu(P^{\mathrm{gen}})$ and $\nu(P^{\mathrm{gen}},I)$ provide its repository metadata and its provenance with respect to the incident context from which it was generated. The insertion operation formally closes the loop between the two phases at the repository level.

To keep the number of candidates manageable, the main closed-loop experiment uses
\begin{equation}\label{eq:reduction}
\mathcal{R}^{(N)}=\mathcal{R}_c\cup\rho_N(\mathcal{R}_g).
\end{equation}
The operator $\rho_N$ partitions generated playbooks by source scenario and groups them by the exact tuple of ATT\&CK IDs, CVEs, D3FEND IDs, artefacts, and phase labels. From each group, it keeps the representative that is ranked highest under a deterministic order. It then retains the Pareto front over model-derived relative risk reduction, ATT\&CK and artefact counts, phase completeness, and inverse action count. The remaining playbooks are ordered lexicographically: first by descending relative risk reduction, ATT\&CK count, D3FEND count, artefact count, and phase completeness, then by ascending action count, and finally by ascending playbook ID. At most $N=50$ playbooks are kept per scenario. No embedding, distance, or clustering is used. The content and provenance of each retained representative remain unchanged.

In the main closed-loop experiment, candidate retrieval instantiates $\mathcal{R}$ as the reduced repository $\mathcal{R}^{(N)}$. For an incident $I$, candidate retrieval is defined as
\begin{equation}\label{eq:retrieve}
\mathcal{P}_{\mathcal{R}}(I)=
\{P_j \mid (P_j,\mu_j,\nu_j)\in\mathcal{R}
\wedge \mathrm{scope}(P_j,I)
\wedge (\mathrm{rel}_{dir}(P_j,I)\vee \mathrm{rel}_{inf}(P_j,I))\}.
\end{equation}
Community playbooks satisfy $\mathrm{scope}$ unconditionally. A generated playbook satisfies $\mathrm{scope}$ only when it matches the incident's source scenario or generation case. The scope condition is an eligibility constraint rather than a ranking criterion. It prevents a generated playbook that was derived from one source profile from gaining an advantage through its direct provenance when a different profile is evaluated. 

Let $\mathcal{T}_{dir}(P)$ denote the ATT\&CK techniques recorded in the provenance properties of $P$ at the level of the playbook or of its steps, namely \texttt{coversAttackTechnique} and \texttt{generatedForAttackTechnique}. Direct relevance is
\[
\mathrm{rel}_{dir}(P,I)=1
\iff
\mathcal{T}_I\cap\mathcal{T}_{dir}(P)\neq\emptyset .
\]
Inferred relevance follows Eq.~\eqref{eq:semantic-chain}. Let $\mathcal{D}_{\mathrm{link}}(P)$ denote the D3FEND techniques explicitly linked to steps of playbook $P$. Then
\[
\mathrm{rel}_{inf}(P,I)=1
\iff
\exists\, t\in\mathcal{T}_I,\;
\exists\, a\in A_T(t),\;
\exists\, d\in D(a)\cap\mathcal{D}_{\mathrm{link}}(P).
\]

The two mechanisms provide complementary evidence. Direct relevance preserves explicit attack provenance when it is available. Inferred relevance reaches candidates without such provenance through the shared knowledge structure of ATT\&CK techniques, artefacts, and D3FEND techniques.

\subsection{Playbook Selection Model}\label{sec:selectionmodel}

Selection operates on $\mathcal{P}=\mathcal{P}_{\mathcal{R}}(I)$. 

\textbf{Defence Coverage (DC):} For each target technique $t$, let $\mathcal{L}_I(t)$ contain the D3FEND predicates for defensive relations that are admitted in Eq.~\eqref{eq:semantic-chain}, link defensive techniques to the artefacts in $A_T(t)$, and have a URI containing \texttt{may-}. Define $\Omega_I=\{(t,r)\mid t\in\mathcal{T}_I,\;r\in\mathcal{L}_I(t)\}$, and let $n_P(t,r)$ count the steps of $P$ linked through $r$ to some $d\in D(a)$ with $a\in A_T(t)$. Then
\[
\begin{aligned}
D_I&=|\Omega_I|,
&
U_P&=\left|\{(t,r)\in\Omega_I\mid n_P(t,r)>0\}\right|,
\\
M_P&=\sum_{(t,r)\in\Omega_I}n_P(t,r),
&
Q_P&=\sum_{(t,r)\in\Omega_I}
\max\!\bigl(n_P(t,r)-1,0\bigr).
\end{aligned}
\]
Defence Coverage is implemented over pairs of an ATT\&CK technique and a D3FEND relation:
\begin{equation}\label{eq:dc}
DC(P\mid I)=
\begin{cases}
\dfrac{U_P}{D_I}
\left(1-\dfrac{Q_P}{M_P}\right),
& D_I>0\text{ and }M_P>0,\\[5pt]
0,&\text{otherwise}.
\end{cases}
\end{equation}
Defence Coverage is distinct from ATT\&CK recall. It evaluates how broadly a candidate covers the universe of such pairs that the implementation derives from the ontology, and it discounts repeated steps that cover the same relation. ATT\&CK recall, which is defined later, instead measures coverage of the target techniques of the incident.

\textbf{Digital Artefact Coverage (DAC):} Let $\mathcal{A}_{\mathrm{rel}}(P,I)\subseteq\mathcal{A}_I$ be the set of distinct artefacts that are related to the incident and linked to candidate $P$. Digital Artefact Coverage is
\begin{equation}\label{eq:dac}
DAC(P\mid I)=
\begin{cases}
\dfrac{|\mathcal{A}_{\mathrm{rel}}(P,I)|}{|\mathcal{A}_I|},&|\mathcal{A}_I|>0,\\[4pt]
0,&\text{otherwise}.
\end{cases}
\end{equation}
$DAC$ therefore depends on the artefact evidence in the current incident context and not on all artefacts that could in principle be associated with its ATT\&CK techniques.

\textbf{Direct ATT\&CK Technique Coverage (DTC):}
Similarly, Direct ATT\&CK Technique Coverage is defined as
\begin{equation}\label{eq:dtc}
DTC(P\mid I)=
\begin{cases}
\dfrac{|\mathcal{T}_{dir}(P)\cap\mathcal{T}_I|}
      {|\mathcal{T}_I|},&|\mathcal{T}_I|>0,\\[4pt]
0,&\text{otherwise}.
\end{cases}
\end{equation}
$DTC$ complements the coverage criteria that rely on the ontology. Explicit ATT\&CK provenance carried by a candidate remains visible to the ranking model even when the ontology path through digital artefacts in Eq.~\eqref{eq:semantic-chain} is incomplete or yields different evidence.

\textbf{Context and Operational Criteria:}
The remaining criteria are scenario and context relevance ($TC$), model-derived relative risk reduction normalised over the candidate pool ($RC$), CVE coverage ($CC$), and action-budget fit ($AC$). $TC=1$ for a matching generated source, $TC=0$ for a known mismatch, and $TC$ is missing otherwise.

Let $RR(P)$, $\mathcal{C}(P)$, and $\ell_P$ denote the model-derived relative risk reduction, the CVEs, and the action count recorded in the provenance component associated with $P$. For playbooks without a recorded action count, the implementation uses the number of playbook steps as $\ell_P$. Let
\[
\mathcal{P}_{RR}
=
\{Q\in\mathcal{P}\mid RR(Q)\text{ is available}\},
\qquad
M_{RR}
=
\max_{Q\in\mathcal{P}_{RR}} RR(Q).
\]
For an available $RR(P)$,
\[
RC(P)=
\begin{cases}
\dfrac{RR(P)}{M_{RR}}, & M_{RR}>0,\\[5pt]
0, & M_{RR}\leq0.
\end{cases}
\]
If $RR(P)$ is unavailable, $RC(P)$ remains missing and is handled according to the declared missing-value policy.

When candidate CVE evidence is available and $|\mathcal{C}_I|>0$, $CC(P)=|\mathcal{C}(P)\cap\mathcal{C}_I|/|\mathcal{C}_I|$; otherwise $CC$ is missing. For available action counts, $AC(P)=1-(\ell_P-\ell_{\min})/(\ell_{\max}-\ell_{\min})$ where $\ell_{\min}$ and $\ell_{\max}$ are the extremes over the candidate pool, and $AC=1$ if all available counts are equal. Missing values of $TC$, $RC$, $CC$, and $AC$ receive $0.5$ under the primary neutral policy and $0$ under the zero policy. Under the ignore policy, they are omitted and the weights are renormalised. Under all three policies, absent $DC$, $DAC$, and $DTC$ values remain active criteria with the value zero. This distinction separates contextual metadata that is unavailable from coverage that is observed to be missing. The primary neutral policy avoids treating missing provenance of heterogeneous community playbooks as evidence of an operational mismatch.

\textbf{Weighted Score:}
Selection is formulated as an explicit additive decision model so that the contribution of each criterion remains inspectable rather than being hidden in a learned ranking function.
The coverage-only baseline is
\begin{equation}\label{eq:score}
S_{\mathrm{cov}}(P\mid I)=0.5\,DC(P\mid I)+0.5\,DAC(P\mid I).
\end{equation}
The closed-loop-balanced score is
\begin{equation}\label{eq:closed-loop-score}
\begin{aligned}
S_{\mathrm{CL}}(P\mid I)
={}&0.25\,DC+0.20\,DAC+0.20\,DTC+0.10\,TC\\
 &+0.15\,RC+0.07\,CC+0.03\,AC .
\end{aligned}
\end{equation}
These are fixed heuristic weights; they were neither learned from data nor elicited from experts. Robustness is evaluated through one-at-a-time perturbations and 5,000 seeded Dirichlet weight draws. For a selected scoring profile $S\in\{S_{\mathrm{cov}},S_{\mathrm{CL}}\}$, the deterministic top-1 choice is
\begin{equation}\label{eq:selection}
P^\star=
\min_{\mathrm{lex}}
\left\{
P\in\mathcal{P}:
S(P\mid I)=\max_{Q\in\mathcal{P}}S(Q\mid I)
\right\},
\end{equation}
so exact score ties select the lexicographically smallest stable playbook ID.

\textbf{Selected, Achievable, and Normalised Combined Recall:}
Let $\mathcal{T}_{inf}(P,I)\subseteq\mathcal{T}_I$ denote the target ATT\&CK techniques connected to $P$ through the path via digital artefacts in Eq.~\eqref{eq:semantic-chain}. Combined ATT\&CK coverage is
\[
\mathcal{T}_{cov}(P,I)=
(\mathcal{T}_{dir}(P)\cap\mathcal{T}_I)
\cup
\mathcal{T}_{inf}(P,I).
\]
Combined coverage is a set union, not the arithmetic sum of direct and inferred recall. Direct and inferred recall are $|\mathcal{T}_{dir}(P)\cap\mathcal{T}_I|/|\mathcal{T}_I|$ and $|\mathcal{T}_{inf}(P,I)|/|\mathcal{T}_I|$, respectively. Selected combined, achievable, and normalised recall are
\begin{equation}\label{eq:recall}
Recall(P,I)=
\frac{|\mathcal{T}_{cov}(P,I)|}{|\mathcal{T}_I|},
\end{equation}
\begin{equation}\label{eq:achievable}
Achievable(I,\mathcal{P})=
\frac{\left|\bigcup_{Q\in\mathcal{P}}\mathcal{T}_{cov}(Q,I)\right|}
{|\mathcal{T}_I|},
\end{equation}
\begin{equation}\label{eq:nrecall}
NRecall(P,I,\mathcal{P})=
\frac{|\mathcal{T}_{cov}(P,I)|}
{\left|\bigcup_{Q\in\mathcal{P}}\mathcal{T}_{cov}(Q,I)\right|}.
\end{equation}

The three quantities answer different questions. $Recall(P,I)$ measures the coverage of target techniques obtained by the selected playbook. $Achievable(I,\mathcal{P})$ measures the union of target techniques covered somewhere in the eligible candidate pool and is therefore the coverage ceiling of that pool. $NRecall(P,I,\mathcal{P})$ measures the fraction of that reachable union captured by the selected playbook. A metric is reported as zero when its denominator is zero.

\textbf{Coverage-Oriented Selection Rules:}
The canonical selector in Eq.~\eqref{eq:selection} chooses a single playbook according to the active MCDM scoring profile. The evaluation additionally considers two coverage-oriented top-1 rules and a bounded greedy portfolio over the same eligible candidate set $\mathcal{P}=\mathcal{P}_{\mathcal{R}}(I)$. These rules do not change candidate retrieval or criterion computation; they change only the final decision rule.

All three rules use the closed-loop-balanced score $S_{\mathrm{CL}}$ as their composite score. Where the rules below break ties by risk reduction, generated records use the relative value $RR(P)$ defined in Eq.~\eqref{eq:generated-relative-risk}, and records without provenance on relative risk use the available absolute risk reduction as a fallback.

The \emph{coverage-primary} rule selects the candidate with the largest combined ATT\&CK recall:
\begin{equation}\label{eq:cov-primary}
P^{\star}_{\mathrm{CP}}(I)=\operatorname*{arg\,max}_{P\in\mathcal{P}} Recall(P,I).
\end{equation}
If several candidates attain the same combined recall, ties are resolved by higher $S_{\mathrm{CL}}$, fewer actions, higher available risk reduction, and finally the stable playbook identifier.

For the \emph{relative-coverage-constrained} rule, let $r_{\max}(I)=\max_{Q\in\mathcal{P}} Recall(Q,I)$ denote the best combined recall attainable by a single eligible candidate. For a coverage retention factor $\beta\in(0,1]$, the feasible set and the selected playbook are
\begin{equation}\label{eq:cov-constrained}
\begin{aligned}
\mathcal{F}_{\beta}(I)&=\left\{P\in\mathcal{P}\;\middle|\;Recall(P,I)\geq\beta\,r_{\max}(I)\right\},\\
P^{\star}_{\beta}(I)&=\operatorname*{arg\,max}_{P\in\mathcal{F}_{\beta}(I)} S_{\mathrm{CL}}(P\mid I).
\end{aligned}
\end{equation}
Remaining ties are resolved by higher combined recall, fewer actions, higher available risk reduction, and finally the stable identifier. The implementation applies a negligible numerical tolerance to the coverage comparison. The evaluation uses $\beta=0.9$. The constraint therefore retains candidates that achieve at least 90\% of the best recall of a single candidate for the incident. It does not require coverage of 90\% of all incident techniques.

The third rule selects a portfolio of at most $m$ playbooks. Starting with $B_0(I)=\emptyset$, iteration $j$ selects the candidate with the largest marginal contribution to previously uncovered techniques:
\begin{equation}\label{eq:portfolio-greedy}
\begin{aligned}
P_j&=\operatorname*{arg\,max}_{P\in\mathcal{P}\setminus B_{j-1}(I)}
\left|
\mathcal{T}_{cov}(P,I)\setminus\bigcup_{Q\in B_{j-1}(I)}\mathcal{T}_{cov}(Q,I)
\right|,\\
B_j(I)&=B_{j-1}(I)\cup\{P_j\}.
\end{aligned}
\end{equation}
Ties are resolved as in the coverage-primary rule. The procedure terminates when $m$ playbooks have been selected or when no remaining candidate covers a new technique. The final set is denoted $B(I)$. The evaluation uses $m=3$, which is an upper bound and not a required portfolio size.

For a selected portfolio $B=B(I)$, combined and normalised portfolio recall are
\begin{equation}\label{eq:portfolio-recall}
\begin{aligned}
Recall_{\mathrm{port}}(B,I)&=
\frac{\left|\bigcup_{P\in B}\mathcal{T}_{cov}(P,I)\right|}{|\mathcal{T}_I|},\\
NRecall_{\mathrm{port}}(B,I,\mathcal{P})&=
\frac{\left|\bigcup_{P\in B}\mathcal{T}_{cov}(P,I)\right|}
{\left|\bigcup_{Q\in\mathcal{P}}\mathcal{T}_{cov}(Q,I)\right|}.
\end{aligned}
\end{equation}
The convention for a zero denominator that is used for the recall measures of a single playbook applies here as well.

\section{Architecture and Workflow}\label{sec:architecture}
\begin{figure}[t]
\centering
\resizebox{\textwidth}{!}{
\begin{tikzpicture}[x=1cm,y=1cm,font=\small]
  \filldraw[phasebox, fill=phaseone] (0,0) rectangle (18.45,-2);
  \filldraw[phasebox, fill=phasetwo] (0,-3.55) rectangle (18,-5.25);

  \node[font=\bfseries\large] at (8.85,-0.32) {Phase 1: Attack-Graph-Based Repository Population};
  \node[font=\bfseries\large] at (10.75,-3.87) {Phase 2: Closed-Loop Playbook Selection};

  \node[stage, minimum width=2.55cm] (inputs) at (1.75,-1.35) {Topology, CVEs\\ATT\&CK mapping};
  \node[stage, minimum width=2.85cm] (ag) at (5,-1.35) {Attack-graph\\incident generation};
  \node[stage, minimum width=2.75cm] (cm) at (8.15,-1.35) {Risk-aware\\countermeasures};
  \node[stage, minimum width=2.85cm] (prov) at (11.4,-1.35) {Step-level playbooks\\+ provenance};
  \node[stage, fill=repository, minimum width=2cm] (genrepo) at (14.3,-1.35) {Generated\\repository};
  \node[stage, fill=repository, minimum width=2.45cm] (reduce) at (17,-1.35) {Signature/Pareto\\reduction};

  \draw[flow] (inputs) -- (ag);
  \draw[flow] (ag) -- (cm);
  \draw[flow] (cm) -- (prov);
  \draw[flow] (prov) -- (genrepo);
  \draw[flow] (genrepo) -- (reduce);

  \node[draw, rounded corners=6pt, fill=knowledge, minimum width=7.2cm, minimum height=0.9cm, align=center, font=\bfseries\small] (know) at (10.4,-2.88) {Shared Knowledge and Explicit Provenance: ATT\&CK, CVE, D3FEND, Artefacts, Hosts, Risk};
  \node[stage, fill=repository, minimum width=2.0cm] (commrepo) at (1,-2.88) {Community\\repository};
  \draw[flow] (reduce.south) -- (reduce.south |- know.north);
  \draw[flow] (commrepo) -- (know);

  \draw[dashedflow] (ag.south |- know.north) -- ++(0,0.28) -| (ag.south);
  \draw[dashedflow] (ag.south |- know.north) -- ++(0,0.28) -| (cm.south);
  \draw[dashedflow] (prov.south) -- (prov.south |- know.north);

  \node[stage, minimum width=2.55cm] (scenario) at (1.95,-4.58) {Scenario profile\\ATT\&CK, CVE, case};
  \node[stage, minimum width=3.0cm] (retrieval) at (5.5,-4.58) {Strict direct +\\inferred retrieval};
  \node[stage, minimum width=3.0cm] (decision) at (8.85,-4.58) {Explicit selection\\criteria (MCDM)};
  \node[stage, fill=repository, minimum width=2.95cm] (ranking) at (12.15,-4.58) {Selected playbook\\or ranking};
  \node[stage, minimum width=2.7cm] (diag) at (15.55,-4.58) {Achievable +\\portfolio diagnostics};

  \draw[flow] (scenario) -- (retrieval);
  \draw[flow] (retrieval) -- (decision);
  \draw[flow] (decision) -- (ranking);
  \draw[flow] (ranking) -- (diag);
  \draw[dashedflow] (commrepo.south) -- ++(0,-0.12) -| (retrieval.north);
  \draw[dashedflow] (reduce.east) -- ++(0.2,0) -- ++(0,-4) -| (retrieval.south);
  \draw[flow] (retrieval.north |- know.south) -- ++(0,-0.12) -| (retrieval.north) ;
\end{tikzpicture}
}
\vspace{-1.9em}
\caption{Closed-loop dual-phase architecture. Phase~1 transforms topology, CVE, and ATT\&CK inputs into provenance-rich playbooks and a reduced generated repository. Phase~2 retrieves community and generated candidates using direct ATT\&CK provenance and artefact-mediated D3FEND inference, ranks them with the MCDM model, and reports achievable-coverage and portfolio diagnostics.}
\label{fig:architecture}
\end{figure}
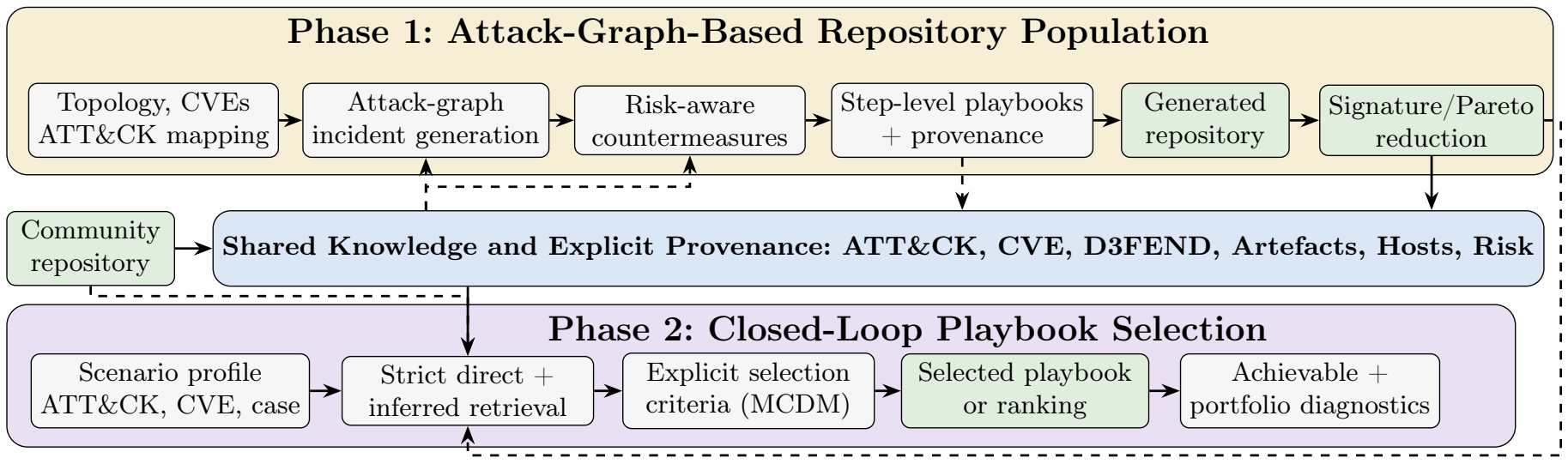

This section describes how the system model is realised as the dual-phase workflow shown in Fig.~\ref{fig:architecture}.

\subsection{Positioning within the Playbook Management Lifecycle}
Playbook-assisted incident response can be understood as a lifecycle that is supported by tools and covers playbook creation, repository management, selection at incident time, execution, reporting, sharing, and refinement~\cite{req}. This work focuses on two steps of that lifecycle that are only weakly automated: \emph{playbook generation} and \emph{playbook selection}. Execution, reporting, sharing, and feedback remain integration points outside the scope of this paper. Within this lifecycle, generated records are candidate playbooks that are intended to be reviewed and adapted before operational use, and a selected playbook is a recommendation to the analyst.

\subsection{Phase 1: Model-Driven Generation}\label{sec:phase1}
\begin{figure}[t]
\centering
\resizebox{0.95\textwidth}{!}{\begin{tikzpicture}[x=1cm,y=1cm,font=\small]
  \node[extinput, minimum width=2.45cm] (topo) at (0,-0.55) {Topology + host\\vulnerabilities};
  \node[data] (cve) at (0,-2.55) {Curated \\ CVE--ATT\&CK \\ mapping};
  \node[stage, minimum width=2.75cm] (mulval) at (3.45,-0.55) {MulVAL graph\\inference};
  \node[stage, minimum width=2.55cm] (path) at (6.55,-0.55) {Attack-path\\extraction};
  \node[stage, minimum width=3.15cm] (profile) at (9.95,-0.55) {Incident profile\\ATT\&CK, CVE, hosts};
  \node[stage, minimum width=2.85cm] (risk) at (13.5,-0.55) {D3FEND +\\risk scoring};
  \node[stage, minimum width=3.0cm] (export) at (16.95,-0.55) {Step-level \\ provenance export};
  \node[stage, fill=repository, minimum width=3.0cm] (owl) at (16.95,-2.40) {Generated repository\\entries + provenance};
  \node[data] (d3) at (8,-2.35) {D3FEND\\ontology};

  \draw[flow] (topo.east) -- ++(0.45,0) |- (mulval.west);
  \draw[flow] (cve.east) -- ++(0.25,0) |- (mulval.west);
  \draw[flow] (mulval) -- (path);
  \draw[flow] (path) -- (profile);
  \draw[flow] (profile) -- (risk);
  \draw[flow] (risk) -- (export);
  \draw[flow] (export) -- (owl);
  \draw[dashedflow] (d3.east) -- ++(0,0.25) -| (risk.south);
  \draw[dashedflow] (profile.south) -- ++(0,-0.4) -| (owl.north);
\end{tikzpicture}
}
\vspace{-0.9em}
\caption{Detailed repository-population workflow for Phase~1. Topology, vulnerability, CVE, and ATT\&CK inputs are transformed through MulVAL attack-graph inference and path extraction into incident contexts. D3FEND and the CVSS-derived internal risk model support countermeasure derivation, after which normalised playbook records are materialised with CVE, host, artefact,
risk, and step-level ATT\&CK provenance. Repository reduction is applied after insertion as shown in Fig.~\ref{fig:architecture}.}
\label{fig:generation}
\end{figure}
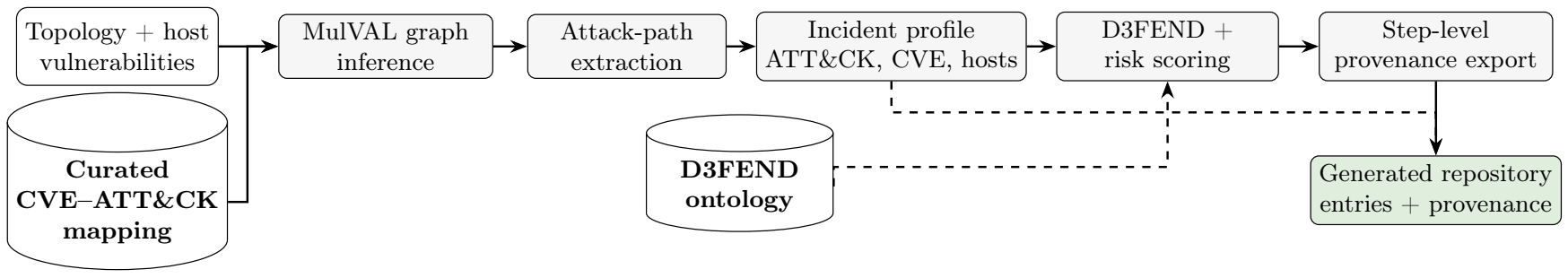

Fig.~\ref{fig:generation} shows in detail the workflow for repository population that is summarised in the upper part of Fig.~\ref{fig:architecture}. Each run receives a network topology, the vulnerabilities of the hosts, the start location of the attacker, and the goal of the attacker. The vulnerabilities are given as CVEs and are mapped to ATT\&CK techniques through a curated CVE-to-ATT\&CK mapping table that is released with the implementation. The table was compiled from two public datasets, a set of ATT\&CK-to-CVE mappings\footnote{Mapping MITRE ATT\&CK to CVEs for Impact, Center for Threat-Informed Defense: \url{https://github.com/center-for-threat-informed-defense/attack_to_cve}} and the CVE2CAPEC database.\footnote{CVE2CAPEC: \url{https://github.com/Galeax/CVE2CAPEC}} The techniques of the source profiles are looked up in these datasets by their ATT\&CK name. Where no vulnerability is listed for a technique, the vulnerabilities of its parent technique or of its sub-techniques are used. For each technique with at least one vulnerability, the table holds the one with the highest CVSS Base score. The experiments target code execution on a designated host, which keeps the semantics of the generated incidents consistent across scenarios.

\textbf{Incident Derivation from Attack Graphs:} MulVAL infers attack graphs from the configured inputs, namely the topology, the vulnerabilities, the attacker location, and the goal~\cite{Ou2005MulVAL}. Paths are extracted by breadth-first search. Each enumerated path from the attacker to an \texttt{execCode} fact is converted into an incident object that contains the affected assets, CVEs, ATT\&CK techniques, and the severity, exploitability, and impact values derived from CVSS. Conceptually, this step produces the technique sequence $\tau(\pi)$ of Eq.~\eqref{eq:attack-sequence} and the corresponding incident context of Eq.~\eqref{eq:incident-context}.

\textbf{Risk-Aware Countermeasure Derivation:}
For each technique of the incident, the ontology layer retrieves the D3FEND defensive techniques that are linked through artefacts, using the knowledge relations defined in Eq.~\eqref{eq:semantic-chain}. D3FEND does not provide quantitative values for the effectiveness of these techniques. Candidate countermeasures are therefore prioritised with a path-risk model that we define on the basis of the CVSS v3.1 Base exploitability and impact subscores.\footnote{Common Vulnerability Scoring System v3.1: \url{https://www.first.org/cvss/v3-1}} The model supports a deterministic prioritisation of countermeasures and an estimate of relative risk reduction. It is a heuristic and not a calibrated probability or loss model.

\emph{Path-risk model.}
Let $J_0=(e_j,\iota_j)_{j=1}^{n}$ denote the original ordered path whose elements carry vulnerabilities, where $e_j$ and $\iota_j$ are the exploitability and impact subscores of path element $j$ derived from CVSS. The
implemented path-risk model is
\begin{equation}
\label{eq:path-risk-model}
R(J)=
\sum_{i=1}^{n}
\left(
    \prod_{j=1}^{i}\frac{e_j(J)}{10}
\right)
\left(
    \sum_{j=1}^{i}\iota_j(J)
\right).
\end{equation}
The divisor $10$ is a fixed scaling choice of the implementation and not a normalisation by the theoretical maximum CVSS v3.1 exploitability subscore (approximately $3.89$). The multiplicative term captures cumulative exploitability along the path, whereas the additive term accumulates impact.

\emph{Adjustment by countermeasures.} The generation mechanism associates each strategy class of countermeasures with deterministic adjustment directives for selected attributes of the CVSS Base vector. A directive either leaves an attribute unchanged (\emph{NE}) or
moves its value by one level on the ordered CVSS scale None, Low, High:
\texttt{High} raises the value by one level and \texttt{Low} lowers it by one
level. A value that is already at the end of the scale is not changed. For
User Interaction, \texttt{High} sets the value to Required and \texttt{Low}
sets it to None. The labels therefore denote the direction in which a metric
value is moved, not the direction of the resulting risk change. Applying candidate countermeasure $c$ to the relevant vulnerability produces an adjusted path $J_0[c]$. For this path, the CVSS exploitability and impact subscores are recomputed, and with them the path risk of Eq.~\eqref{eq:path-risk-model}. The signed stand-alone risk difference of the candidate is
\begin{equation}
\label{eq:standalone-risk-gain}
\Delta(c;J_0)=R(J_0)-R(J_0[c]).
\end{equation}
A positive value indicates a reduction according to the internal path-risk model. A value of zero or below indicates that the candidate provides no stand-alone reduction in the context of the original path. A directive may increase or decrease the internal score relative to the original vector, so the adjustment mapping is not assumed to reduce risk monotonically.

Table~\ref{tab:cvss-adjustment} shows representative adjustment directives
used by the generation mechanism. These mappings are not part of the CVSS standard.
A candidate whose strategy class has no directive in the mapping receives a stand-alone difference of zero and is not applied in the calculation of residual risk.

\begin{table}[t]
\centering
\caption{Representative countermeasure-to-CVSS adjustment mapping used by
the generation heuristic. Rows are CVSS v3.1 Base metrics and columns are
strategy classes with their tactic. \texttt{High} and \texttt{Low} move the
metric value one level up or down, and NE denotes no effect. The Scope metric
is not part of the mapping, and the evaluated implementation changes neither
Attack Vector nor Scope.}
\label{tab:cvss-adjustment}
\small
\setlength{\tabcolsep}{6pt}
\begin{tabular}{lcccc}
\toprule
\textbf{CVSS Base metric} &
\makecell{\textbf{Process}\\\textbf{Analysis}\\(Detect)} &
\makecell{\textbf{Execution}\\\textbf{Isolation}\\(Isolate)} &
\makecell{\textbf{Process}\\\textbf{Eviction}\\(Evict)} &
\makecell{\textbf{Restore}\\\textbf{Access}\\(Restore)} \\
\midrule
Attack Vector          & NE   & NE   & NE   & NE  \\
Attack Complexity      & High & High & High & NE  \\
Privileges Required    & NE   & High & High & NE  \\
User Interaction       & NE   & NE   & NE   & NE  \\
Confidentiality impact & High & High & High & NE  \\
Integrity impact       & High & High & High & NE  \\
Availability impact    & Low  & High & High & Low \\
\bottomrule
\end{tabular}
\end{table}

\emph{Illustrative adjustment.}
Consider a vulnerability with the CVSS vector
\[
\texttt{CVSS:3.1/AV:L/AC:L/PR:N/UI:R/S:U/C:H/I:H/A:H}.
\]
For the \emph{Process Analysis} strategy in
Table~\ref{tab:cvss-adjustment}, Attack Complexity is changed from
\texttt{L} to \texttt{H} and Availability impact from \texttt{H} to
\texttt{L}. Confidentiality and Integrity impact are already at \texttt{H}, so
their \texttt{High} directives have no effect, and the remaining attributes
are unchanged.
The adjusted vector is therefore
\[
\texttt{CVSS:3.1/AV:L/AC:H/PR:N/UI:R/S:U/C:H/I:H/A:L}.
\]
Under the CVSS v3.1 equations, the original vector has an exploitability
subscore of approximately $1.83$, an impact subscore of approximately $5.87$,
and a Base score of $7.8$. After the illustrative adjustment, exploitability
decreases to approximately $1.05$, impact to approximately $5.45$, and the
Base score to $6.5$. The generation mechanism does not rank the candidate
directly by the difference between these Base scores. Instead, the recomputed
exploitability and impact subscores are substituted into
Eq.~\eqref{eq:path-risk-model}, and candidate prioritisation uses the
stand-alone difference $\Delta(c;J_0)$ from
Eq.~\eqref{eq:standalone-risk-gain}.

\emph{Candidate retention and contextual calculation of residual risk.}
Stand-alone differences are used first to rank candidates separately within
the configured response groups corresponding to Detection, Containment,
Eradication, and Recovery (implemented through the D3FEND tactics Detect, Isolate, Evict, and Restore). Up to $K$ candidates per group are retained.
This top-$K$ step determines the candidate actions available for export.

Residual risk is computed contextually over the retained candidate set. Starting from the original path $J_0$, the procedure repeatedly evaluates
the current marginal gain of every remaining retained candidate. At each
iteration, the candidate with the largest current gain is applied only when
that gain exceeds $10^{-9}$. Because each application modifies the current
path state, the marginal gains of the remaining candidates are recomputed
after every iteration. The procedure terminates when no remaining retained
candidate yields a positive gain, producing the residual path
$J_K^{\star}$.

For the generated playbook $P^{\mathrm{gen}}=\mathrm{Gen}_{K}(I;M,s)$ of
Eq.~\eqref{eq:insert}, the resulting model-derived relative risk reduction of the playbook is
\begin{equation}
\label{eq:generated-relative-risk}
RR(P^{\mathrm{gen}})=
\begin{cases}
\dfrac{\max\{R(J_0)-R(J_K^{\star}),0\}}{R(J_0)},
& R(J_0)>0,\\[6pt]
0, & R(J_0)\leq0.
\end{cases}
\end{equation}
The exporter records the original and the residual path risk together with the absolute reduction
$\max\{R(J_0)-R(J_K^{\star}),0\}$ and the relative value $RR(P)$.
The relative value in Eq.~\eqref{eq:generated-relative-risk} is used for the reduction of the generated repository and later, after normalisation over the candidate pool, for the $RC$ criterion during playbook selection.

All candidates that pass the top-$K$ filter of their group are exported as playbook steps after duplicate entries have been removed. Only the subset that was applied greedily with a positive gain contributes to the residual risk and hence to $RR(P)$. The evaluated repository schema does not record this applied subset separately.

\textbf{Playbook Export, Repository Insertion, and Curation:} For each incident path, the playbook exports the candidates that pass the top-$K$ filter of their group as normalised workflow records and as CACAO-shaped JSON whose steps carry commands of type \texttt{manual}. The export is therefore a machine-readable interchange representation and not an executable CACAO workflow. The resulting records are materialised as ontology entries with the available provenance of their steps according to Eqs.~\eqref{eq:repository}--\eqref{eq:insert}. After insertion, generated records are curated using the deterministic reduction operator $\rho_N$ of Eq.~\eqref{eq:reduction}.

\subsection{Phase 2: Ontology-Based Selection}\label{sec:phase2}
\begin{figure}[t]
\centering
\resizebox{0.92\textwidth}{!}{
\begin{tikzpicture}[x=1cm,y=1cm,font=\small]
  \node[data, minimum width=2.5cm] (kb) at (0.7,-0.85) {ATT\&CK / D3FEND\\shared knowledge};
  \node[stage, fill=repository, minimum width=2.8cm] (community) at (0.7,-2.2) {Community\\playbooks};
  \node[stage, fill=repository, minimum width=2.8cm] (generated) at (4.65,-0.1) {Reduced generated\\playbooks};
  \node[stage, minimum width=3.15cm] (store) at (4.65,-1.75) {Ontology-backed\\repository};

  \node[stage, minimum width=3.05cm] (profile) at (8.35,-1.15) {Scenario profile\\ATT\&CK, CVE, case};
  \node[stage, minimum width=3.05cm] (direct) at (8.35,0.1) {Direct ATT\&CK\\provenance};
  \node[stage, minimum width=3.05cm] (inferred) at (8.35,-2.4) {Artefact-mediated\\D3FEND inference};
  \node[stage, minimum width=2.75cm] (union) at (11.75,-1.75) {Source-scoped\\candidate union};
  \node[stage, minimum width=2.85cm] (logic) at (15.1,-1.75) {Top-1 MCDM\\selection};
  \node[stage, fill=repository, minimum width=3.1cm] (out) at (18.5,-1.75) {Coverage + portfolio\\diagnostics};

  \draw[flow] (kb.east) -- (store.west);
  \draw[flow] (community.east) -- (store.west);
  \draw[flow] (generated.south) -- (store.north);
  \draw[flow] (profile.north) -- (direct.south);
  \draw[flow] (profile.south) -- ++(0,-0.25) -| (inferred.north);
  \draw[flow] (store.east) -- (direct.west);
  \draw[flow] (store.east) -- (inferred.west);
  \draw[flow] (direct.east) -- (union.west);
  \draw[flow] (inferred.east) -- (union.west);
  \draw[flow] (union) -- (logic);
  \draw[flow] (logic) -- (out);
\end{tikzpicture}
}
\caption{Detailed incident-time selection workflow for Phase~2. Scenario profiles are evaluated against community and reduced generated repository entries using explicit ATT\&CK provenance and artefact-mediated D3FEND inference. Repository-membership and source-scope conditions are applied before the direct and inferred channels are combined. Eligible candidates are ranked
through the declared top-1 MCDM model, while coverage-oriented and portfolio measures are evaluated as additional diagnostics.}
\label{fig:selection}
\end{figure}
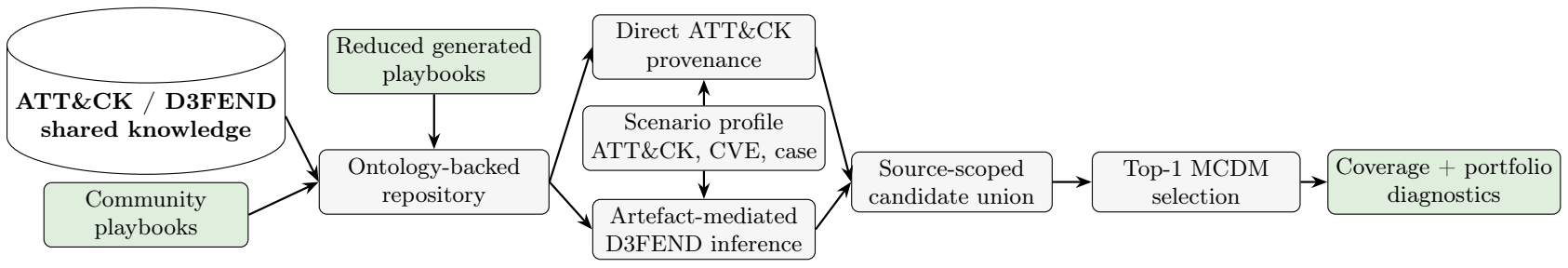

Fig.~\ref{fig:selection} shows in detail the workflow for selection at incident time that is summarised in the lower part of Fig.~\ref{fig:architecture}. D3FEND provides the vocabulary of defensive techniques, the community repository provides playbook steps in natural language, and the generated repository provides playbooks that are derived from attack paths and carry explicit provenance. The study corpus contains 469 playbooks drawn from FortiSOAR,
Rapid7, and Cortex XSOAR,\footnote{\url{https://github.com/luduslibrum/awesome-playbooks}} consistent with prior work on community playbooks~\cite{Schlette2024}.

Community and generated records are represented in the same knowledge store, which is backed by an ontology, together with playbook steps, actions, artefacts, actuators, source labels, and available provenance metadata. D3FEND is available in the same GraphDB environment so that defensive knowledge and repository content can be queried together.

\textbf{Ontology Population and Semantic Alignment:}
Community playbook steps are often expressed in heterogeneous natural language, so candidate links to formal D3FEND techniques are precomputed before retrieval at incident time. We use weighted cosine similarity over \texttt{all-MiniLM-L6-v2} Sentence-BERT embeddings for this alignment~\cite{Reimers2019SentenceBERT}. The field weights are $0.10$ for playbook and technique names, $0.20$ for playbook and technique descriptions, $0.10$ for step and sub-technique names, $0.20$ for step and sub-technique descriptions, $0.20$ for actions, and $0.20$ for artefacts. Missing text is represented by the empty string, and the weights remain fixed and are not renormalised. Stable top-1 selection is applied with an effective threshold of zero. For each eligible playbook step, it retains at most one candidate link to a D3FEND technique, and only if the score of this link is non-negative. The resulting links are materialised in the ontology store and used as retrieval aids, so selection at incident time does not recompute SBERT embeddings.

\textbf{Candidate Retrieval:}
Given an incident scenario, retrieval is implemented through SPARQL queries over the integrated GraphDB repository and follows two complementary mechanisms. The direct mechanism matches the ATT\&CK techniques of the scenario against explicit ATT\&CK provenance of playbooks or of their steps. The inferred mechanism follows the semantic chain $\textit{ATT\&CK technique}\rightarrow\textit{artefact}\rightarrow\textit{D3FEND technique}\rightarrow\textit{playbook step}\rightarrow\textit{playbook}$. The conditions on repository membership and source scope are applied before the two channels are combined. The resulting union realises the candidate set $\mathcal{P}_{\mathcal{R}}(I)$ of Eq.~\eqref{eq:retrieve}.

\textbf{MCDM Ranking and Playbook Choice:}
The retrieved candidates are ranked using the decision model of Section~\ref{sec:selectionmodel}, that is, the scoring profiles of Eqs.~\eqref{eq:score}--\eqref{eq:closed-loop-score} with the policies for missing values defined there and the top-1 choice of Eq.~\eqref{eq:selection}. The coverage-primary, relative-coverage-constrained, and portfolio rules defined in Eqs.~\eqref{eq:cov-primary}--\eqref{eq:portfolio-recall} are evaluated separately as selection diagnostics. They are not part of the canonical balanced ranking rule.

\section{Evaluation}\label{sec:evaluation}

The evaluation validates the deterministic integration pipeline at the technical and construct levels. It examines repository population, ontology insertion, candidate retrieval, and explicit selection under fixed inputs and policies. It does not evaluate the operational correctness, actionability, or safety of generated procedures.

The evaluation examines three technical properties. The first is whether fixed attack and vulnerability inputs produce reproducible playbook records with rich provenance. The second is whether these records can be integrated with community playbooks and expand the ATT\&CK coverage that can be reached in the repository. The third is whether explicit ranking and portfolio objectives exploit that candidate space reproducibly. Generation indicators therefore characterise the construction process. Recall measures characterise what can be reached in the repository and how the selector behaves.

\subsection{Evaluation Design and Reproducibility}
\label{sec:evaluation-design}

Table~\ref{tab:setup} summarises the evaluation design across generation, repository integration, and selection at incident time. For generation, three families of Erd\H{o}s--R\'enyi topologies are used for the scaling analysis. A fixed set of scenario graphs is used for the sensitivity analysis over $K$ and for repository construction. This set contains one MulVAL attack graph for each of the 16 source profiles. For each profile, the CVE and ATT\&CK technique pairs available for its attack steps are assigned to ten hosts that are connected in a line topology. The attacker is located on the Internet, and the goal is code execution on the last host. The sensitivity experiment evaluates $K=1,\ldots,10$, and $K=3$ is fixed for repository construction and all downstream selection experiments. The selection corpus contains 469
community playbooks from three vendors, 4,016 precomputed SBERT links from steps to D3FEND techniques, and the generated repository represented in GraphDB. Selection is evaluated on the 16 sector-labelled ICS attack profiles described below. In the primary closed-loop evaluation, generated candidates are restricted to their originating source profile through the scope condition of Eq.~\eqref{eq:retrieve}. The experiment is therefore source-conditioned: the generated records are derived from the same source profiles that define the selection targets.

The evaluation measures follow the definitions in Section~\ref{sec:selectionmodel} and are listed in Table~\ref{tab:setup}. For a generated playbook, direct ATT\&CK recall is the fraction of the ATT\&CK techniques of the originating incident that appear in the step-level provenance of its exported steps. Structural four-phase completeness is the fraction of the four configured phase labels that occur in the playbook. Both values are averaged over the generated playbooks. Selection is compared across three repository modes: community-only ($\mathcal{R}_c$), generated-reduced ($\rho_N(\mathcal{R}_g)$), and augmented-reduced ($\mathcal{R}^{(N)}$ of Eq.~\eqref{eq:reduction}). Community-only selection is ranked with the coverage-only profile $S_{\mathrm{cov}}$ of Eq.~\eqref{eq:score}, whereas generated-reduced and augmented-reduced selection are ranked with the closed-loop-balanced profile $S_{\mathrm{CL}}$ of Eq.~\eqref{eq:closed-loop-score}. Aggregate selection recall values are unweighted arithmetic means over the 16 incident profiles: each measure is first computed per profile and then averaged. The aggregates are therefore not ratios of pooled technique counts, and mean normalised recall is not the ratio of mean combined and mean achievable recall.

\textbf{Countermeasure-Cap Diagnostic:}
To put the fixed value $K=3$ into context, the sensitivity analysis also reports a simple recommendation that is based on the metrics over the evaluated range $K\in\{1,\ldots,10\}$. Let $\overline{r}_{\mathrm{dir}}(K)$ and $\overline{RR}(K)$ denote the mean direct ATT\&CK recall and mean model-derived relative risk reduction at cap $K$. The diagnostic selects
\begin{equation}\label{eq:k-rule}
K^\star=\min\left\{K\in\{1,\ldots,10\}\;\middle|\;
\begin{aligned}
&\overline{r}_{\mathrm{dir}}(K)\geq 0.99\max\nolimits_k\overline{r}_{\mathrm{dir}}(k)\\
&\land\;\overline{RR}(K)\geq 0.99\max\nolimits_k\overline{RR}(k)
\end{aligned}
\right\}.
\end{equation}
The maxima in Eq.~\eqref{eq:k-rule} are the observed maxima within the tested range.

\begin{table}[t]
\centering
\caption{Evaluation design for the generation, repository-integration, and
selection experiments.}
\label{tab:setup}
\scriptsize
\setlength{\tabcolsep}{3pt}
\begin{tabular}{>{\raggedright\arraybackslash}p{0.13\textwidth}
>{\raggedright\arraybackslash}p{0.26\textwidth}
>{\raggedright\arraybackslash}p{0.27\textwidth}
>{\raggedright\arraybackslash}p{0.26\textwidth}}
\toprule
\textbf{Phase} & \textbf{Inputs / corpus} &
\textbf{Scenarios / variants} & \textbf{Measures}\\
\midrule
Generation &
MulVAL graphs, fixed scenario and vulnerability inputs, CVE--ATT\&CK and
D3FEND mappings, normalised exporter, provenance exporter &
Three Erd\H{o}s--R\'enyi topology families (Fig.~\ref{fig:scaling}); fixed
scenario-graph set; sensitivity over $K=1,\ldots,10$; $K=3$ used for
repository construction and selection &
Generated records, mean action count, direct ATT\&CK recall, mean distinct
artefact count, structural four-phase completeness, and model-derived
relative risk reduction\\

Selection corpus &
469 community playbooks from three vendors (corpus type per~\cite{Schlette2024}), D3FEND,
4,016 precomputed SBERT step links, and GraphDB &
16 sector-labelled ICS profiles assembled from Empl et
al.~\cite{Empl2024}; ordered ATT\&CK lists evaluated as sets &
Direct, inferred, combined, achievable, and normalised ATT\&CK recall;
candidate and selected-source diagnostics\\

Closed-loop top-1 &
Community playbooks plus 167 reduced generated playbooks with
ATT\&CK, CVE, host, artefact, phase, and risk provenance &
Community-only, generated-reduced, and augmented-reduced;
generated candidates are source-restricted &
Selected source, direct, inferred, combined, and achievable recall;
MCDM criteria, paired uncertainty, missing-value policies,
source-restriction checks, and determinism\\

Coverage and portfolio &
Augmented-reduced candidate tables &
Closed-loop-balanced, coverage-primary, relative-coverage-constrained (\(\beta=0.9\)), and
greedy portfolio with at most three playbooks &
Top-1 and portfolio combined recall, normalised recall relative to the
candidate-pool ceiling, and weight sensitivity\\
\bottomrule
\end{tabular}
\end{table}

The implementation, fixed input configurations, generated records, ontology queries, intermediate candidate tables, and evaluation outputs are provided in the accompanying repository.\footnote{\href{https://github.com/Fraunhofer-FIT-DSAI/Playbook_Generation_and_Selection} {https://github.com/Fraunhofer-FIT-DSAI/Playbook\_Generation\_and\_Selection}} Two complete executions of the selection evaluation across the three repository modes produced identical candidate sets, criterion values, ranking scores, selected playbooks, and reported recall values. The accompanying artefacts additionally provide the results per profile, the analyses of the reduction cap and of missing values, diagnostics of the SBERT similarity scores, checks of source restriction and leakage, and the intermediate outputs used in the robustness analyses reported below.

\subsection{Generation Phase Results}
The evaluation of the generation phase examines the observed scaling on the tested synthetic topologies, the diversity of the reduced $K=3$ repository, and the sensitivity to the countermeasure cap $K$ per phase.

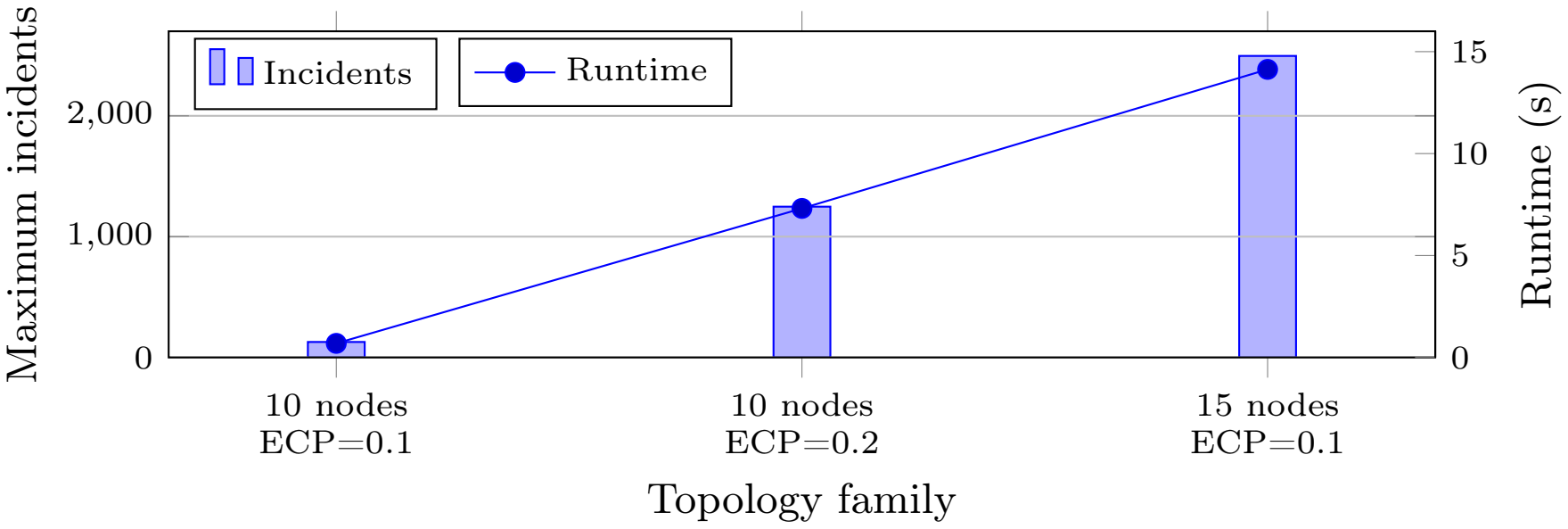
\begin{figure}[tb]
\centering
\begin{tikzpicture}
\begin{axis}[
    width=0.9\textwidth,
    height=4cm,
    ybar,
    bar width=12pt,
    ymin=0, ymax=2700,
    ylabel={Maximum incidents},
    xlabel={Topology family},
    symbolic x coords={A,B,C},
    xtick=data,
    xticklabels={{\shortstack{10 nodes\\ECP=0.1}},{\shortstack{10 nodes\\ECP=0.2}},{\shortstack{15 nodes\\ECP=0.1}}},
    xticklabel style={align=center},
    legend style={at={(0.02,0.98)},anchor=north west, font=\scriptsize},
    ymajorgrids=true,
    axis on top,
    enlarge x limits=0.18,
]
\addplot coordinates {(A,128) (B,1248) (C,2496)};
\addlegendentry{Incidents}
\end{axis}

\begin{axis}[
    width=0.9\textwidth,
    height=4cm,
    axis y line*=right,
    axis x line=none,
    ymin=0, ymax=16,
    ylabel={Runtime (s)},
    symbolic x coords={A,B,C},
    xtick=\empty,
    enlarge x limits=0.18,
    legend style={at={(0.445,0.98)},anchor=north east, font=\scriptsize},
]
\addplot+[mark=*] coordinates {(A,0.69) (B,7.31) (C,14.13)};
\addlegendentry{Runtime}
\end{axis}
\end{tikzpicture}
\vspace{-1.5em}
\caption{Observed generation scaling across three tested random-topology
families. Incident counts increase with graph density and node count, while
runtime remains below 15\,s for the tested configurations. ECP denotes the
edge-creation probability of the Erd\H{o}s--R\'enyi topology generator.}
\label{fig:scaling}
\end{figure}

\textbf{Observed Scaling:}
Fig.~\ref{fig:scaling} reports the maximum observed result for each tested family of random topologies. Each family comprises several randomly generated topologies with two vulnerabilities per host. As graph density and node count increase, the number of feasible attack paths grows sharply. The maximum number of generated incidents rises from 128 in the sparse setting with 10 nodes to 1,248 in the denser setting with 10 nodes and 2,496 in the setting with 15 nodes. Execution time increases from 0.69\,s to 7.31\,s and 14.13\,s, respectively.
These are observed measurements for the tested synthetic configurations and are not estimates of production scalability.

\begin{figure}[t]
\centering
\begin{tikzpicture}
  \definecolor{pbblack}{HTML}{1F2933}
  \definecolor{pbblue}{HTML}{2F6B8A}
  \definecolor{pbgold}{HTML}{A66E20}
  \begin{groupplot}[
    group style={group size=2 by 1, horizontal sep=1.15cm},
    width=0.43\linewidth,
    height=3.2cm,
    xtick={1,2,3,4},
    xticklabels={ATT\&CK,Hosts,CVEs,{Path triples}},
    x tick label style={rotate=40,anchor=east,font=\tiny},
    tick label style={font=\scriptsize},
    label style={font=\scriptsize},
    enlarge x limits=0.16,
    ymajorgrids,
    grid style={draw=gray!25},
    axis line style={draw=pbblack},
    tick style={draw=pbblack},
  ]
    \nextgroupplot[
      ybar,
      bar width=11pt,
      ymin=0,
      ymax=1,
      ytick={0,0.2,0.4,0.6,0.8,1.0},
      ylabel={Jaccard distance},
      title={Set-overlap diversity},
      title style={font=\scriptsize},
    ]
      \addplot[fill=pbblue,draw=none] coordinates {(1,0.686500) (2,0.000000) (3,0.543958) (4,0.927901)};

    \nextgroupplot[
      ybar,
      bar width=11pt,
      ymin=0,
      ymax=7.2,
      ytick={0,2,4,6},
      ylabel={Shannon entropy (bits)},
      title={Distributional diversity},
      title style={font=\scriptsize},
    ]
      \addplot[fill=pbgold,draw=none] coordinates {(1,4.341698) (2,3.321928) (3,3.495743) (4,6.779611)};
  \end{groupplot}
\end{tikzpicture}
\vspace{-1em}
\caption{Diversity profile of the retained $K=3$ generated repository. Jaccard distance is averaged over 13,861 unordered playbook pairs, while entropy is calculated over occurrence-level distributions. }
\label{fig:diversity-profile}
\end{figure}
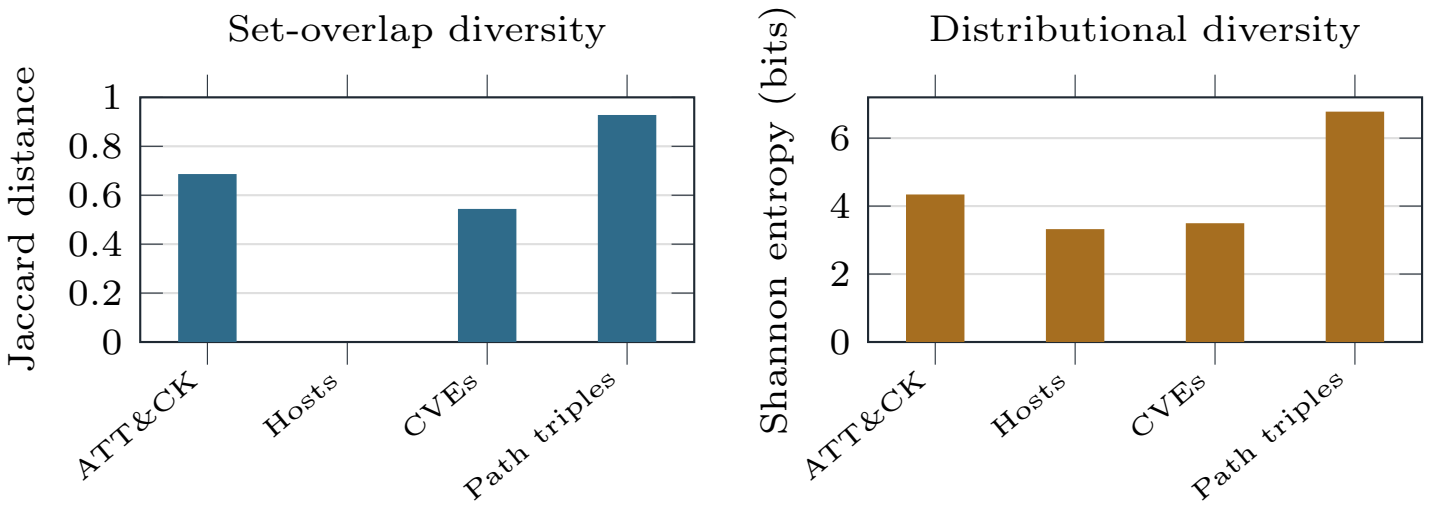

\textbf{Diversity Diagnostics:}
For the 167 playbooks retained at $K=3$
(Table~\ref{tab:reduction-by-scenario}), diversity is
measured over all 13,861 unordered playbook pairs. For each representation,
we compute the mean pairwise Jaccard distance between the sets of the individual playbooks and the Shannon entropy over all occurrences of the values. The mean Jaccard distances are 0.69 for ATT\&CK techniques, 0.00 for hosts, 0.54 for CVEs, and 0.93 for the \texttt{(host,CVE,ATT\&CK)} triples of the incident paths. The corresponding entropy values are 4.34, 3.32, 3.50, and 6.78 bits. All retained paths contain the same ten host identifiers, which explains the distance of zero for hosts. The host entropy describes how often the hosts occur and not how the host sets vary. Fig.~\ref{fig:diversity-profile} summarises these results.

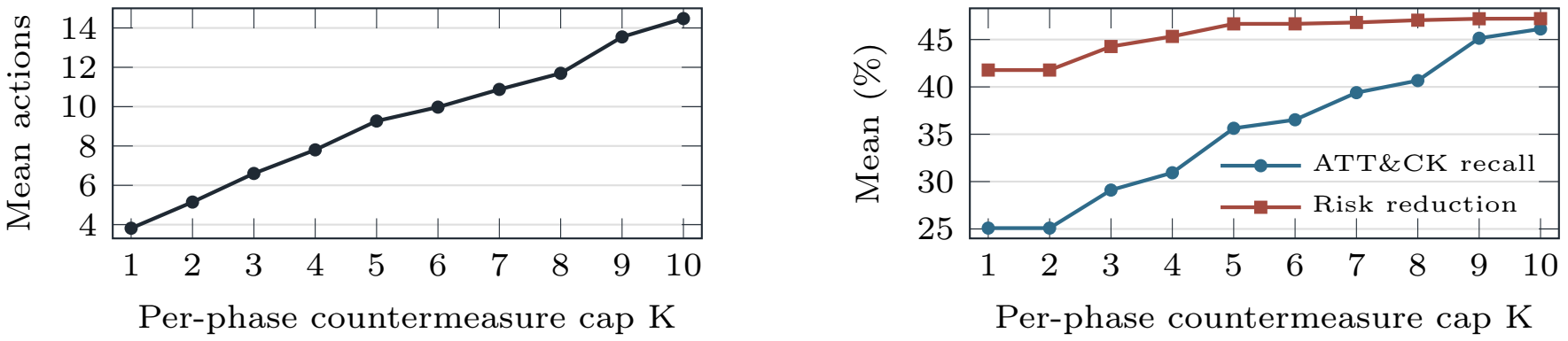
\begin{figure}[t]
\centering
\begin{tikzpicture}
  \definecolor{pbblack}{HTML}{1F2933}
  \definecolor{pbblue}{HTML}{2F6B8A}
  \definecolor{pbred}{HTML}{A44A3F}
  \begin{groupplot}[
    group style={group size=2 by 1, horizontal sep=2cm},
    width=0.49\linewidth,
    height=3.3cm,
    xmin=0.7,
    xmax=10.3,
    xtick={1,2,3,4,5,6,7,8,9,10},
    xlabel={Per-phase countermeasure cap K},
    tick label style={font=\scriptsize},
    label style={font=\scriptsize},
    ymajorgrids,
    grid style={draw=gray!25},
    axis line style={draw=pbblack},
    tick style={draw=pbblack},
  ]
    \nextgroupplot[
      ylabel={Mean actions},
      ymin=3.3,
      ymax=15.0,
      ytick={4,6,8,10,12,14},
    ]
      \addplot[
        color=pbblack,
        thick,
        mark=*,
        mark size=1pt,
      ] coordinates {
        (1,3.8165993945509586)
        (2,5.1475782038345100)
        (3,6.6020433905146310)
        (4,7.8019677093844600)
        (5,9.2681634712411700)
        (6,9.9750252270433900)
        (7,10.8752522704339040)
        (8,11.6946266397578200)
        (9,13.5441473259334000)
        (10,14.4779263370333000)
      };

    \nextgroupplot[
      ylabel={Mean (\%)},
      ymin=24,
      ymax=48.3,
      ytick={25,30,35,40,45},
      legend style={
        draw=none,
        fill=none,
        font=\tiny,
        at={(0.7,0)},
        anchor=south,
        cells={anchor=west},
      },
    ]
      \addplot[
        color=pbblue,
        thick,
        mark=*,
        mark size=1pt,
      ] coordinates {
        (1,25.087568873832750)
        (2,25.087568873832750)
        (3,29.103113537712430)
        (4,30.933896136658495)
        (5,35.629990349654833)
        (6,36.527662654365480)
        (7,39.391787996732497)
        (8,40.666719723543640)
        (9,45.138713701087560)
        (10,46.116852265628755)
      };
      \addlegendentry{ATT\&CK recall}

      \addplot[
        color=pbred,
        thick,
        mark=square*,
        mark size=1pt,
      ] coordinates {
        (1,41.777771375363190)
        (2,41.777771375363190)
        (3,44.264445275971614)
        (4,45.329769119541380)
        (5,46.656114293812740)
        (6,46.659887540813680)
        (7,46.804318715457977)
        (8,47.044477005638480)
        (9,47.197346387160466)
        (10,47.209492432622774)
      };
      \addlegendentry{Risk reduction}
  \end{groupplot}
\end{tikzpicture}
\vspace{-1em}
\caption{Generation sensitivity for positive per-phase countermeasure caps $K=1,\ldots,10$. The left panel shows mean action count; the right panel shows direct ATT\&CK recall and model-derived relative risk reduction. }
\label{fig:quality}
\end{figure}

\textbf{Generation Sensitivity:}
Fig.~\ref{fig:quality} reports the sensitivity to the countermeasure cap per phase for $K=1,\ldots,10$. Across this range, mean action count,
direct ATT\&CK recall, and model-derived relative risk reduction increase
from $3.817$, $0.251$, and $0.418$ at $K=1$ to $14.478$, $0.461$, and
$0.472$ at $K=10$, respectively. Structural four-phase completeness remains $0.954$ throughout. Incident derivation is unaffected by the cap: every run yields 7,928 records with the same mean original path risk.

The diagnostic in Eq.~\eqref{eq:k-rule} returns $K^\star=10$, the upper boundary of the evaluated range. Model-derived risk reduction changes only marginally over the upper part of the range, whereas direct ATT\&CK recall continues to increase up to the largest evaluated value. Because the rule contains no term for the cost of actions, it identifies a setting that maximises the metrics.

For repository construction and downstream selection, we fix the more compact configuration $K=3$, which produces 7,928 playbooks with 6.602 mean actions, 3.073 mean distinct artefacts, 0.291 mean direct ATT\&CK recall, 0.954 mean structural four-phase completeness, and 0.443 mean model-derived relative risk reduction. Relative to $K=10$, the generated workflows are less than half as long, at lower direct ATT\&CK recall and slightly lower model-derived relative risk reduction. This trade-off between length and detail also appears in practice. The usability study by Stevens et al. reports that responders want playbooks that are concise and clean to follow during a crisis, while playbooks often lack sufficient detail for real-world use~\cite{Stevens2022Ready}.

\subsection{Selection Phase Results}

For evaluation, we assembled one ICS attack profile for each of the 16 critical infrastructure sectors using the vulnerability scenarios reported by Empl et al.~\cite{Empl2024}. Each profile is stored as an ordered list of ATT\&CK techniques and treated as a set for coverage calculations. The profiles contain 91 distinct techniques in total, mean pairwise Jaccard similarity is 0.562, and one pair has identical technique sets. We therefore use them as a bounded comparative benchmark rather than as a statistically representative sample of ICS incidents.

For the $K=3$ generation pool, deterministic reduction retains 167 of the 7,928 generated records (Table~\ref{tab:reduction-by-scenario}), and the same reduced repository is used in the generated-reduced and augmented-reduced conditions. The value $N=50$ is a maximum per profile and not a required output size, and no profile reaches it.

\begin{table}[t]
\centering
\caption{Generated and retained playbooks by source profile for the $K=3$
repository. Generation was capped at 500 incidents per profile; incidents
without derived countermeasures produce no record.}
\label{tab:reduction-by-scenario}
\scriptsize
\setlength{\tabcolsep}{3pt}
\begin{tabularx}{\textwidth}{
>{\raggedright\arraybackslash}Xrr
>{\raggedright\arraybackslash}Xrr}
\toprule
\textbf{Profile} & \textbf{Generated} & \textbf{Retained} &
\textbf{Profile} & \textbf{Generated} & \textbf{Retained}\\
\midrule
Chemical                         & 500 & 12 &
Financial Services               & 500 & 26\\
Commercial Facilities            & 500 & 13 &
Food and Agriculture             & 500 & 14\\
Communications                    & 500 & 3 &
Government Facilities            & 500 & 14\\
Critical Manufacturing           & 500 & 12 &
Healthcare and Public Health     & 436 & 11\\
Dams                             & 500 & 16 &
Information Technology           & 492 & 7\\
Defense Industrial Base          & 500 & 6 &
Nuclear Reactors, Materials, and Waste & 500 & 5 \\
Emergency Services               & 500 & 2 &
Transportation Systems           & 500 & 6\\
Energy                            & 500 & 6 &
Water and Wastewater Systems     & 500 & 14\\
\midrule
\multicolumn{4}{r}{\textbf{Total}} &
\textbf{7,928} & \textbf{167}\\
\bottomrule
\end{tabularx}
\end{table}

\textbf{Reduction Sensitivity:} A sensitivity analysis over $N\in\{5,10,15,25,50\}$, run on GraphDB, retains 75, 125, 155, 166, and 167 playbooks, respectively. Retrieval and the criteria that are relative to the pool were recomputed for each repository state. Aggregate selected recall and the winner split of augmented-reduced selection (10 generated and 6 community playbooks) remain unchanged. The primary result is therefore stable across the tested reduction caps.

\textbf{Reduction Audit:} A comparison with the unreduced $K=3$ pool, also run on GraphDB, produced the same source split of 10 generated to 6 community playbooks and the same mean selected combined recall of $0.243$. Nevertheless, the canonical reducer removes the generated candidate with the highest score from the unreduced pool in 11 profiles. In eight of these profiles, a generated playbook is still selected, but it is a different one. In the remaining three, a community playbook wins both before and after reduction. Reduction therefore preserves the source split and the mean selected combined recall, but not all selected playbook IDs. In eight profiles, canonical reduction also removes part of the target ATT\&CK techniques that the generated playbooks cover together. We therefore evaluate a coverage-preserving variant. It starts from the canonical reduction and greedily re-adds generated playbooks of the same profile until the direct target-technique coverage of the unreduced generated pool is recovered. Table~\ref{tab:reduction-ablation} compares the two variants.

\begin{table}[t]
\centering
\caption{GraphDB-backed reduction alternatives for augmented-reduced selection.
G/C denotes generated/community top-1 winners. Normalised recall is selected
combined coverage relative to achievable candidate-pool coverage.}
\label{tab:reduction-ablation}
\scriptsize
\setlength{\tabcolsep}{4pt}
\begin{tabular}{lrrrrr}
\toprule
\textbf{Reduction} &
\textbf{Size} &
\textbf{G/C} &
\textbf{Combined} &
\textbf{Achievable} &
\textbf{Normalised}\\
\midrule
Canonical       & 167 & 10/6 & 0.243 & 0.353 & 0.694\\
Coverage-preserving    & 178 & 10/6 & 0.243 & 0.357 & 0.685\\
\bottomrule
\end{tabular}
\end{table}

The coverage-preserving variant increases achievable recall from $0.353$ to $0.357$ without changing mean selected combined recall or the 10/6 source split. Its lower normalised recall follows from the larger denominator, which is the achievable coverage, and not from lower selected coverage. The 167-record repository remains the canonical configuration.

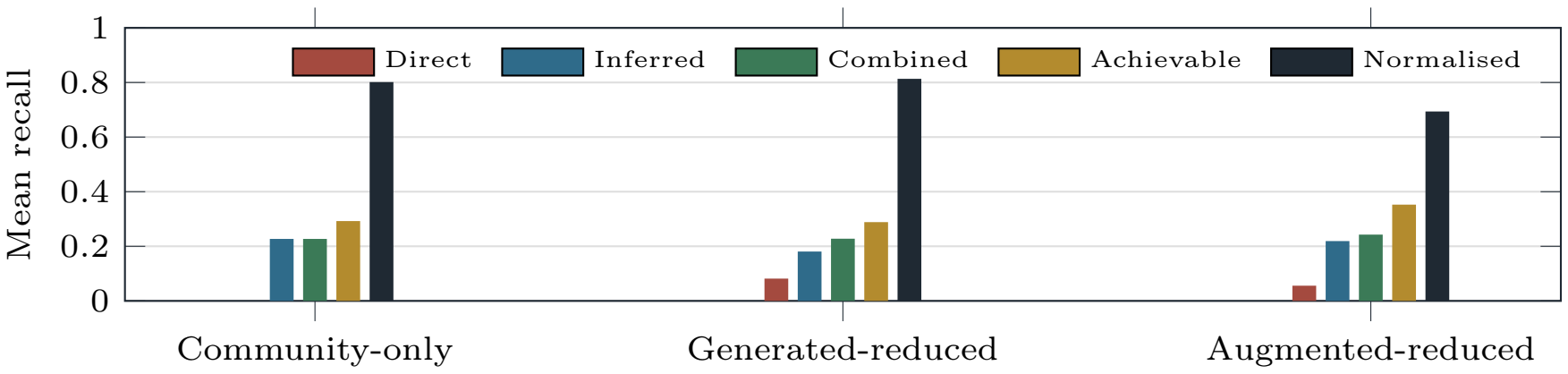
\begin{figure}[t]
\centering
\begin{tikzpicture}
  \definecolor{pbblack}{HTML}{1F2933}
  \definecolor{pbblue}{HTML}{2F6B8A}
  \definecolor{pbgreen}{HTML}{3B7A57}
  \definecolor{pbred}{HTML}{A44A3F}
  \definecolor{pbgold}{HTML}{B38B2E}
  \begin{axis}[
    width=\linewidth,
    height=3.6cm,
    ybar,
    bar width=5pt,
    ymin=0,
    ymax=1,
    ytick={0,0.2,0.4,0.6,0.8,1.0},
    ylabel={Mean recall},
    symbolic x coords={Community-only,Generated-reduced,Augmented-reduced},
    xtick=data,
    enlarge x limits=0.18,
    tick label style={font=\scriptsize},
    label style={font=\scriptsize},
    ymajorgrids,
    grid style={draw=gray!25},
    axis line style={draw=pbblack},
    tick style={draw=pbblack},
    legend columns=5,
    legend style={
      draw=none,
      fill=none,
      font=\tiny,
      at={(0.99,0.99)},
      anchor=north east,
      /tikz/every even column/.append style={column sep=4pt},
    },
  ]
    \addplot[fill=pbred, draw=none, area legend] coordinates {
      (Community-only,0)
      (Generated-reduced,0.081632503890000)
      (Augmented-reduced,0.055643904762125)
    };
    \addlegendentry{Direct}

    \addplot[fill=pbblue, draw=none, area legend] coordinates {
      (Community-only,0.226998250148750)
      (Generated-reduced,0.180778281164813)
      (Augmented-reduced,0.219081456686000)
    };
    \addlegendentry{Inferred}

    \addplot[fill=pbgreen, draw=none, area legend] coordinates {
      (Community-only,0.226998250148750)
      (Generated-reduced,0.227753781167563)
      (Augmented-reduced,0.242758375876000)
    };
    \addlegendentry{Combined}

    \addplot[fill=pbgold, draw=none, area legend] coordinates {
      (Community-only,0.292339945652562)
      (Generated-reduced,0.288473212956187)
      (Augmented-reduced,0.352531511996438)
    };
    \addlegendentry{Achievable}

    \addplot[fill=pbblack, draw=none, area legend] coordinates {
      (Community-only,0.801417305282312)
      (Generated-reduced,0.813318452381000)
      (Augmented-reduced,0.693728336131125)
    };
    \addlegendentry{Normalised}
  \end{axis}
\end{tikzpicture}
\caption{Mean direct, inferred, combined, achievable, and normalised ATT\&CK recall across repository modes. Achievable recall denotes the candidate-pool coverage ceiling, whereas normalised recall measures selected combined coverage relative to that ceiling.}
\label{fig:closed-loop-main}
\end{figure}

\textbf{Closed-Loop Repository Coverage:}
Fig.~\ref{fig:closed-loop-main} compares the three repository modes. Community-only selection achieves mean direct, inferred, and combined recall of $0.000$, $0.227$, and $0.227$, respectively, with achievable recall of $0.292$ and normalised recall of $0.801$. Generated-reduced selection achieves $0.082$, $0.181$, and $0.228$, with achievable recall of $0.288$ and normalised recall of $0.813$. Combined recall is thus similar in these two modes. In augmented-reduced mode, the corresponding values are $0.056$, $0.219$, and $0.243$, with achievable recall of $0.353$ and normalised recall of $0.694$. Augmented-reduced therefore attains the highest combined and achievable recall, whereas generated-reduced attains the highest normalised recall. The direct recall of augmented-reduced is lower than that of generated-reduced because community playbooks are selected in some profiles, and these carry no generated provenance.

\textbf{Statistical Comparison:} Across the 16 profiles, augmented-reduced is compared with community-only using paired uncertainty estimates. Achievable recall increases by $0.0602$ (bootstrap 95\% CI $[0.0435,0.0779]$; Holm-adjusted permutation $p=0.00031$). The mean difference in selected combined recall, augmented-reduced minus community-only, is $0.0158$ (95\% CI $[-0.0072,0.0361]$; Holm-adjusted $p=0.375$) and is not statistically significant. Both $p$-values are Holm-adjusted for multiple comparisons, and the accompanying repository reports the tests for all five recall measures. Community-only selection is ranked with the coverage-only profile and augmented-reduced selection with the balanced profile. The difference in combined recall therefore reflects both the repository mode and the scoring profile, whereas achievable recall is independent of the scoring profile. The statistically supported effect of augmentation is thus the expansion of the coverage that can be reached in the repository.

\textbf{Selection Robustness:}
Robustness of the closed-loop-balanced weights was assessed using one-at-a-time weight perturbations and 5,000 Dirichlet draws around the nominal profile (concentration $100$, seed $20260714$). Across profiles, the nominal winner was reselected in 80.6\% of draws on average. Over the central 95\% of draws (2.5th to 97.5th percentiles), mean combined recall lay between 0.226 and 0.250, mean normalised recall between 0.653 and 0.710, and the number of generated winners between 5 and 16. In the one-at-a-time analysis, each of the seven weights was scaled by factors of 0, 0.5, 1.5, and 2, and the weights were then renormalised. Across these 28 settings, mean combined recall also remained between 0.226 and 0.250, while the number of generated winners varied between 3 and 16. Aggregate ATT\&CK coverage is therefore more stable than the identity or source of the selected top-ranked playbook.

\textbf{Missing-Value Sensitivity:} Under the primary neutral policy, generated and community playbooks are selected in 10 and 6 profiles, respectively, with mean combined recall $0.243$. Assigning zero to missing contextual criteria changes the split to
16/0 but reduces mean combined recall to $0.226$. The ignore-and-renormalise policy yields a 14/2 split and mean combined recall $0.234$. In all six profiles in which a community playbook is selected under the neutral policy, an eligible generated playbook exists for comparison and no exact score tie occurs. The winner split therefore depends on the missing-value policy, whereas mean combined recall stays between $0.226$ and $0.243$.

\textbf{Coverage-Oriented Selection:} The gap between selected and achievable recall motivates decision rules that treat ATT\&CK coverage more explicitly. On the same candidate tables of the augmented-reduced repository, the coverage-primary rule (Eq.~\eqref{eq:cov-primary}) achieves mean combined recall of $0.268$ and mean normalised recall of $0.766$. The relative-coverage-constrained rule (Eq.~\eqref{eq:cov-constrained}, $\beta=0.9$) achieves $0.265$ and $0.758$, respectively. The greedy portfolio (Eq.~\eqref{eq:portfolio-greedy}) with at most three playbooks reaches mean combined recall of $0.350$ and mean normalised portfolio recall of $0.994$. Fig.~\ref{fig:selection-profiles} compares these rules with the closed-loop-balanced top-1 selector. The portfolio captures nearly all ATT\&CK coverage that can be reached from the eligible candidate pool. The remaining gap to complete incident coverage is therefore primarily associated with the coverage that the repository offers and not with the selection within that repository.

\begin{figure}[t]
\centering
\begin{tikzpicture}
  \definecolor{pbblue}{HTML}{2F6B8A}
  \definecolor{pbgreen}{HTML}{3B7A57}
  \definecolor{pbblack}{HTML}{1F2933}
  \begin{axis}[
    width=\linewidth,
    height=3.5cm,
    ybar,
    bar width=13pt,
    ymin=0,
    ymax=1,
    ytick={0,0.2,0.4,0.6,0.8,1.0},
    ylabel={Mean recall},
    xtick={0,1,2,3},
    xticklabels={
      {Closed-loop\\balanced},
      {Coverage\\primary},
      {Relative coverage\\constrained},
      {Portfolio\\$m\leq3$}
    },
    xticklabel style={align=center, font=\scriptsize},
    tick label style={font=\scriptsize},
    label style={font=\scriptsize},
    enlarge x limits=0.12,
    ymajorgrids,
    grid style={draw=gray!25},
    axis line style={draw=pbblack},
    tick style={draw=pbblack},
    legend columns=2,
    legend style={
      draw=none,
      fill=none,
      font=\tiny,
      at={(0.01,0.99)},
      anchor=north west,
      /tikz/every even column/.append style={column sep=6pt},
    },
  ]
    \addplot[fill=pbblue, draw=none, area legend] coordinates {
      (0,0.243)
      (1,0.268)
      (2,0.265)
      (3,0.350)
    };
    \addlegendentry{Combined}

    \addplot[fill=pbgreen, draw=none, area legend] coordinates {
      (0,0.694)
      (1,0.766)
      (2,0.758)
      (3,0.994)
    };
    \addlegendentry{Normalised}
  \end{axis}
\end{tikzpicture}
\caption{Coverage-aware selection in the augmented-reduced repository. Coverage-primary and relative-coverage-constrained ($\beta=0.9$) top-1 rules increase combined and normalised recall relative to the balanced rule, while a portfolio of at most three playbooks nearly reaches the candidate-pool coverage ceiling.}
\label{fig:selection-profiles}
\end{figure}
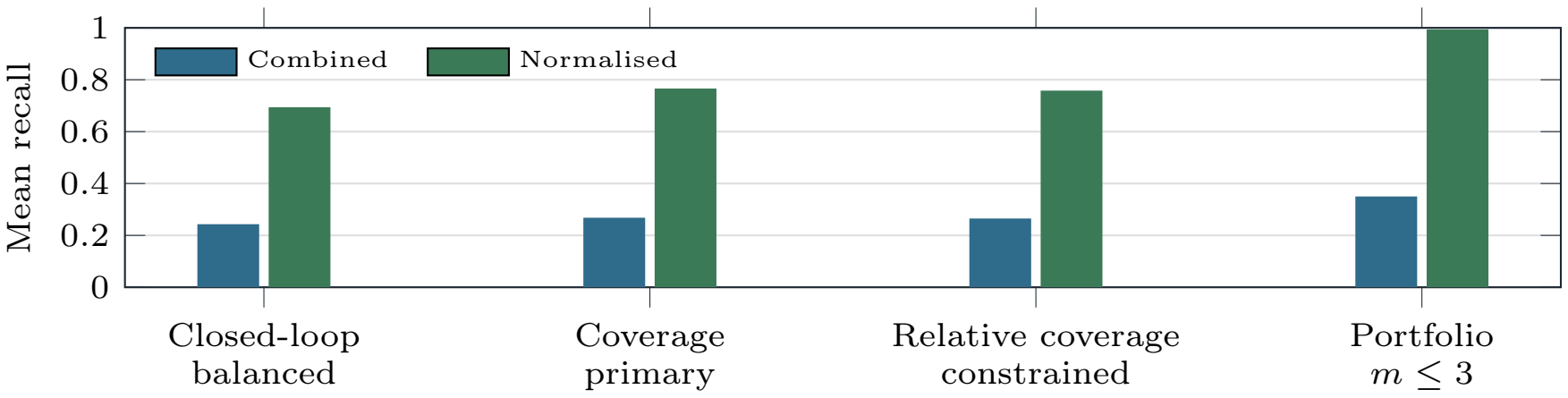

\begin{figure}[t]
\centering
\begin{tikzpicture}
  \definecolor{pbblack}{HTML}{1F2933}
  \definecolor{pbblue}{HTML}{2F6B8A}
  \definecolor{pbgold}{HTML}{B38B2E}
  \begin{axis}[
    xbar=0.5pt,
    width=0.80\linewidth,
    height=4.6cm,
    xmin=0,
    xmax=0.7,
    xtick={0,0.2,0.4,0.6},
    xlabel={Recall},
    ytick={1,2,3,4,5,6},
    yticklabels={{Emergency services},{Food/agriculture},{Nuclear/materials/waste},{Commercial facilities},{Critical manufacturing},{Energy}},
    yticklabel style={font=\scriptsize},
    tick label style={font=\scriptsize},
    label style={font=\scriptsize},
    y dir=reverse,
    bar width=3.8pt,
    xmajorgrids,
    grid style={draw=gray!25},
    axis line style={draw=pbblack},
    tick style={draw=pbblack},
    enlarge y limits=0.09,
    legend columns=3,
    legend style={
      draw=none,
      fill=none,
      font=\scriptsize,
      at={(0.5,1.02)},
      anchor=south,
      /tikz/every even column/.append style={column sep=5pt},
    },
  ]
    \addplot[fill=pbblue,draw=none,area legend] coordinates {(0.149254,1) (0.189189,2) (0.261905,3) (0.166667,4) (0.150000,5) (0.157895,6)};
    \addlegendentry{Combined}

    \addplot[fill=pbgold,draw=none,area legend] coordinates {(0.328358,1) (0.405405,2) (0.452381,3) (0.277778,4) (0.250000,5) (0.263158,6)};
    \addlegendentry{Achievable}

    \addplot[fill=pbblack,draw=none,area legend] coordinates {(0.454545,1) (0.466667,2) (0.578947,3) (0.600000,4) (0.600000,5) (0.600000,6)};
    \addlegendentry{Normalised}
  \end{axis}
\end{tikzpicture}
\vspace{-0.9em}
\caption{Profiles with the weakest normalised recall under the
closed-loop-balanced top-1 selector in the augmented-reduced repository. All profiles tied at the fifth-lowest value are included.}
\label{fig:weak-normalized}
\end{figure}
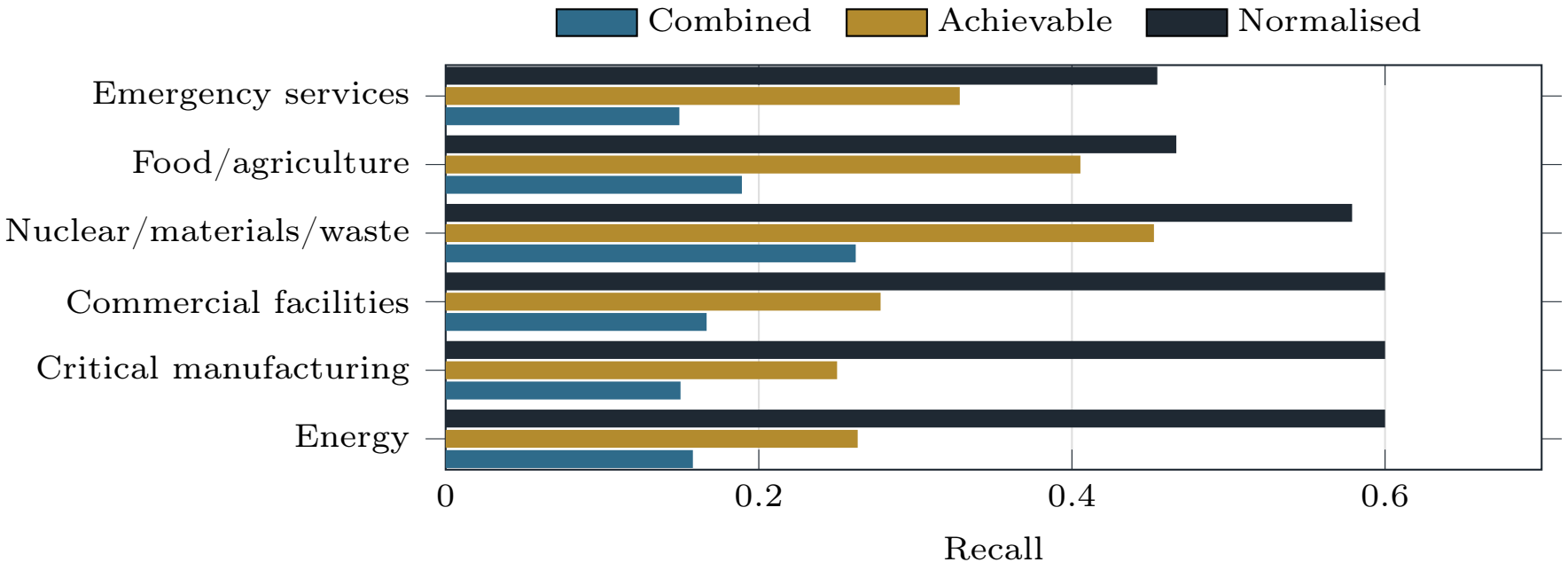

\textbf{Remaining Weak Cases:}
Fig.~\ref{fig:weak-normalized} reports all profiles at or below the fifth-lowest normalised recall value under the closed-loop-balanced top-1 selector in the augmented-reduced repository. Because Commercial Facilities, Critical Manufacturing, and Energy tie at the cutoff of 0.600, all six profiles are included. Emergency Services and Food and Agriculture have
the lowest normalised recall, at 0.455 and 0.467, respectively. In every
shown profile, achievable recall exceeds the selected
playbook's combined recall.

\begin{figure}[!htb]
\centering
\begin{tikzpicture}
\begin{groupplot}[
group style={group size=2 by 1, horizontal sep=2cm},
width=0.4\textwidth,
height=3.5cm,
symbolic x coords={GraphDB,Application},
xtick=data,
ymajorgrids=true,
enlarge x limits=0.2,
]
\nextgroupplot[
    ymin=0, ymax=1300,
    ylabel={RAM usage (MB)},
    title={Memory footprint},
    ybar=10pt,
    bar width=14pt,
]
\addplot coordinates {(GraphDB,965) (Application,1100)};
\nextgroupplot[
    ymin=0, ymax=10,
    ylabel={CPU utilisation (\%)},
    title={Processor usage},
    ybar=10pt,
    bar width=14pt,
]
\addplot coordinates {(GraphDB,8.0) (Application,0.7)};
\end{groupplot}
\end{tikzpicture}
\vspace{-0.9em}
\caption{Resource footprint of the selection prototype during community-playbook selection over the 16 profiles.}
\label{fig:resources}
\end{figure}
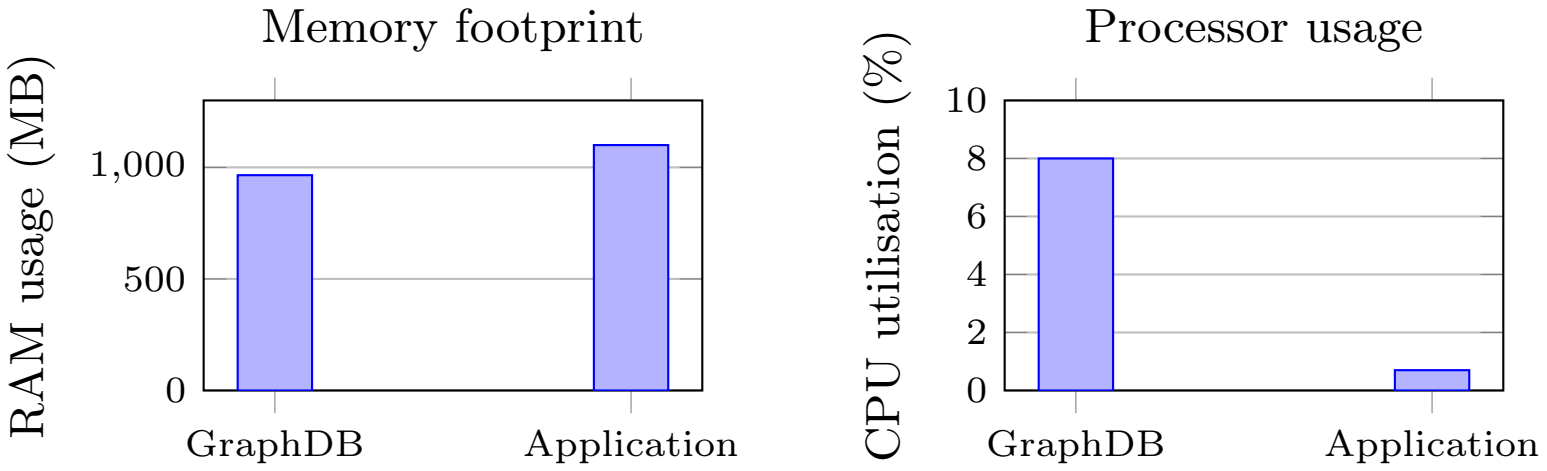

\textbf{Prototype Resource Footprint:}
Fig.~\ref{fig:resources} reports the resource footprint of the selection prototype. It was measured during representative runs of the selection of community playbooks over the 16 profiles on a Windows machine with an Intel Core i5-12500H processor and 16\,GB of RAM. GraphDB used 965\,MB of memory at 8.0\% CPU utilisation, and the application process used 1,100\,MB at 0.7\%. All 16 profiles were processed in approximately 30 seconds, which indicates that the selection workflow runs on commodity hardware.

\section{Discussion}\label{sec:discussion}

The evaluation targets technical and construct-level validity rather than
operational effectiveness. It demonstrates that fixed attack and vulnerability inputs can be transformed reproducibly into machine-readable records with rich provenance. These records can be inserted beside heterogeneous community playbooks and retrieved through explicit provenance and evidence from the ontology. They can then be ranked through declared criteria, rules for missing values, weights, and deterministic tie handling. These properties are prerequisites for inspectable playbook decision support.

\textbf{Implications at the Repository Level:}
The primary effect of repository augmentation is the increase in achievable
ATT\&CK recall from 0.292 to 0.353. The balanced top-1 selector does not convert all of this additional availability into selected coverage, whereas coverage-oriented and portfolio objectives recover substantially more of the reachable space. How useful an enriched repository is therefore depends on the decision objective that is applied to it.

These results support separating repository population and curation from selection at incident time. Generation can enlarge the candidate space, while
selection policies can evolve without regenerating the repository. The
reduction audit further shows that preserving aggregate top-1 outcomes does not imply that the complete coverage of the candidate pool is preserved.
Repository reduction should therefore be evaluated with respect to the selection objective that follows, and not only by the size of the repository or by whether the current top-ranked playbook is preserved.

\textbf{Robustness and Dependence on the Decision Policy:}
The robustness analyses further show that aggregate coverage and individual selection outcomes behave differently. Under perturbed weights and under the alternative policies for missing values, mean combined recall changes only slightly, whereas the source of the selected playbook varies considerably. The numbers of generated and community winners should be interpreted as diagnostics that depend on the policy and not as a general comparison of source quality. Explainable ranking~\cite{AI4SOAR2024}, repository governance~\cite{Paduraru2025}, and inspectable intervention points~\cite{Sihf} therefore remain important as SOC support becomes more automated.

\textbf{Limitations:}
The experiments do not establish that generated actions are technically
correct, actionable, safe to execute, or effective in a live environment.
SBERT links are top-1 retrieval aids with an effective threshold of zero and
were not validated as semantic ground truth. Retrieval and scoring also
inherit the completeness and currency of the ontology layer, so missing or outdated relations between techniques, artefacts, and defences can propagate into candidate sets and criterion values. Structural four-phase completeness records only the presence of configured phase labels. Model-derived relative risk reduction is internal to the path-risk heuristic based on CVSS. It reflects the subset of the exported steps that was applied greedily and does not represent observed mitigation.

The benchmark comprises 16 source-conditioned ICS profiles that are labelled by sector and assembled from a single source study. It therefore does not establish that the profiles are representative of their sectors or that the results generalise to unseen incidents. Because generated candidates are eligible only for the profile from which they were derived, the provenance of the generated pool is aligned with the benchmark by construction, which favours the criteria that use direct provenance. The generation experiments use synthetic topology configurations, whereas the selection benchmark is oriented towards ICS. Community playbooks also differ substantially in
granularity and metadata quality~\cite{Schlette2024}, and structural form
alone does not ensure practitioner usability~\cite{Stevens2022Ready}.
Finally, the selector has not been compared with simpler baselines that use only keywords, ATT\&CK overlap, artefacts, or SBERT.

\textbf{Future Work:}
Future work should address these limitations at four levels. First, generated actions, associations through the ontology, SBERT mappings, and selected recommendations should be assessed by incident response experts and evaluated in a cyber range or in SOC workflows. The assessment should include the practical usefulness of the ranking explanations. Second, the retrieval and ranking design should be compared with the simpler baselines named above. The configuration of the semantic alignment should also be studied systematically, including its sensitivity to the field weights and to the threshold for candidate links. Third, generalisability should be evaluated using independent and unseen incident profiles, broader playbook repositories, and additional information and communication technology (ICT) and ICS settings. This would separate the benefits of repository generation from the alignment that follows from source conditioning.

Fourth, repository curation and decision policies can be extended jointly.
A reduction that preserves coverage or optimises several objectives may be preferable when the repository is intended for portfolio selection. MCDM weights could be calibrated through expert elicitation or empirical decision data. Additional
criteria such as response time, operational cost, expected service impact, and
mapping confidence may also be incorporated. A later operational extension could carry the loop beyond the repository level. Reviewed execution outcomes would then be fed back into playbook revision, semantic mappings, and the adaptation of the selection policy, while provenance and analyst oversight are preserved.

\section{Conclusion}\label{sec:conclusion}

This paper presented a dual-phase framework that connects the deterministic population of a repository from attack graphs with playbook selection backed by an ontology. Generated incidents are transformed into normalised records, minimal CACAO-shaped JSON, and OWL/RDF entries with rich provenance. Community and generated candidates are retrieved through direct ATT\&CK provenance and through D3FEND evidence via digital artefacts, and they are ranked using explicit MCDM criteria.

Using the fixed $K=3$ configuration for repository construction and selection,
generation produced 7,928 records with 6.602 mean actions, 0.291 direct
ATT\&CK recall, 0.954 structural four-phase completeness, and 0.443
model-derived relative risk reduction. Deterministic reduction retained 167 playbooks. On the bounded benchmark of 16 profiles, augmentation increased achievable recall from 0.292 to 0.353, and generated playbooks were selected in 10 of the 16 profiles. The corresponding increase in top-1 combined recall from 0.227 (community-only) to 0.243 (augmented-reduced, balanced selector) was not statistically significant. Coverage-primary selection reached combined recall of 0.268, and a portfolio of at most three playbooks reached combined recall of 0.350 and normalised portfolio recall of 0.994.

These results answer RQ1--RQ3 at the level of the repository and of decision support. RQ1 is addressed through a machine-interpretable representation that separates playbook content, metadata, and provenance and connects ATT\&CK, artefacts, D3FEND, CVEs, hosts, and workflow steps. RQ2 is addressed through a deterministic transformation from structured attack models to records that carry rich provenance and are ready for the repository. RQ3 is addressed through retrieval that uses semantic links and provenance within the source scope, together with the explicit selection of the top-1 playbook or of a compact portfolio. The contribution is therefore a reproducible and inspectable process for populating a repository and selecting playbooks, which exposes and exploits reachable coverage. It is not evidence of operationally validated response procedures.

\begin{credits}
\subsubsection{\ackname} 
    Funded by the European Union. This work has received funding from the  European High Performance Computing Joint Undertaking (JU) and from the  German Federal Ministry of Research, Technology and Space (BMFTR), the  Ministry of Culture and Science of North Rhine-Westphalia (MKW NRW) and  the Hessian Ministry of Science and Research, Arts and Culture (HMWK)  under grant agreement No 101250682.\\
    AI-based writing tools were used for language editing, suggestions, rephrasing and grammar improvement. The generated content has been carefully reviewed after the use of these tools, and the authors take full responsibility for the content of this paper.

\subsubsection{\discintname}
The authors have no competing interests to declare that are relevant to the content of this article.
\end{credits}

\bibliographystyle{splncs04}
\bibliography{mybibliography_arxiv}

\end{document}